%% file: ms_transients.tex
\documentclass[trackchanges]{aastex702}
\usepackage{graphicx}
\usepackage{amsmath, amsfonts}
\usepackage{amssymb,gensymb}
\usepackage{cases}
\usepackage{mathrsfs}
\usepackage{hyperref} 
\usepackage{pifont}
\usepackage{epstopdf}
\usepackage{xcolor}
\usepackage[all]{hypcap}
\usepackage{tikz}
\usepackage{bm}
\usepackage{multirow}
\usepackage{xspace}
\usepackage{rotating}
\usepackage{CJK}
\usepackage{url}
\usepackage{upgreek}
\usepackage{booktabs}
\usepackage{textcomp}
\usepackage{makecell}
\usepackage{enumitem}
\usepackage{csquotes}
\usepackage{afterpage}
\usepackage{caption}
\usepackage{subcaption}
\usepackage{comment}

\newcommand \dasch {\texttt{DASCH~}}

\hypersetup{
    colorlinks=true,       
    linkcolor=blue,        
    citecolor=blue,        
    filecolor=magenta,     
    urlcolor=blue          
}

\begin{document}
\title{Searching for the Palomar Triple-Transients in the Harvard's Digital Access to a Sky Century}

\author[orcid=0009-0001-2692-8398]{Zhengjie Tian}
\affiliation{Laboratory for Space Research, Faculty of Science, The University of Hong Kong, Hong Kong SAR, China}
\affiliation{Department of Earth and Planetary Sciences, Faculty of Science, The University of Hong Kong, Hong Kong SAR, China}
\email{zhengjie@connect.hku.hk} 

\author[orcid=0000-0002-2062-0173]{Quentin Andrew Parker}
\affiliation{Laboratory for Space Research, Faculty of Science, The University of Hong Kong, Hong Kong SAR, China}
\email[show]{quentinp@hku.hk}

\author[orcid=0000-0001-8922-8391,gname='Partha Sarathi', sname='Pal']{Partha Sarathi Pal}
\affiliation{Laboratory for Space Research, Faculty of Science, The University of Hong Kong, Hong Kong SAR, China}
\affiliation{Institute of Astronomy Space and Earth Science, P177, CIT Road, Scheme-7M, Kolkata, 700054, India}
\email{parthasarathi.pal@gmail.com}

\author[orcid=0000-0003-3529-0178]{SeyedAbdolreza Sadjadi}
\affiliation{Laboratory for Space Research, Faculty of Science, The University of Hong Kong, Hong Kong SAR, China}
\email{ssadjadi@hku.hk}

\author[orcid=0000-0003-0869-4847]{Andreas Ritter}
\affiliation{Laboratory for Space Research, Faculty of Science, The University of Hong Kong, Hong Kong SAR, China}
\email{azuri.ritter@gmail.com}

\begin{abstract}

We investigate reported short-lived ``transient" point sources recently discovered on a 1952 
Palomar red exposure and absent from a blue exposure taken 50 minutes later. We analyzed 14,457 \texttt{DASCH} digital 
cut-outs of the area obtained from scanning a century's worth of blue-sensitive plates taken between 1887 and 1989 to look 
for evidence for historical precursors. We applied spatial-background subtraction,
Gaia-based astrometric refinement, image-specific empirical point-spread-function
modeling, and identical selection criteria at the triple transient position and for 10 blank fields looking for viable 
astrophysical images. Of 14,410 cut-outs, 4,505 yielded acceptable astrometric solutions with 850 passing PSF quality 
control. We identified 15 candidates, five at the Triple Transients
position and 10 across the 10 blank fields. The corresponding occurrence
fractions are 0.588\% and 0.118\%. The Palomar transient field excess has an
exact one-sided probability of $p=0.0086$. Further visual inspection and comparison
with resolution-matched Palomar images left 3 from 5 strong candidates \texttt{ac21759}, \texttt{ac40196}, and \texttt{dnb01775} in the Palomar 
transient field. Their Johnson-$B$ magnitudes were  $11.95\pm0.04$, $14.37\pm0.07$, and $14.96\pm0.07$ at 
epochs 1919.66, 1947.31, and 1977.45, respectively. The same vetting applied to the 10 blank fields reduced the transient 
detections from 10 to 3. The most reliable transient detections across all fields have normalized cumulative profiles 
broadly consistent with bona-fide brightness-matched stellar sources on the same plates.
These statistically significant independent source detections against 10 empty fields establish recurrent, short-duration 
optical activity at the reported Palomar transient position region over several decades and strengthen an astrophysical 
interpretation of the 1952 event.

\end{abstract}


\section{Introduction}

The time-domain sky has historically been characterized by classes of optical variability evolving on timescales of days to 
years, including novae, supernovae, eruptive variables, and active galactic nuclei. In recent decades, wide-field synoptic 
surveys such as the Catalina Real-time Transient Survey, the Palomar Transient Factory, Pan-STARRS, the All-Sky Automated 
Survey for Supernovae, and the Zwicky Transient Facility have substantially broadened the empirical foundation of time-
domain astronomy by enabling systematic discovery and classification of diverse transient populations 
\citep{2009ApJ...696..870D,1986ApJ...304....1P,stsci,2017PASP..129j4502K,2019PASP..131a8003M}. In parallel with these 
modern digital programmes and the coming LSST bonanza \citep{2019ApJ...873..111I}, archival photographic plate collections 
have emerged as an important resource for extending time-domain studies over century-long baselines and for probing regimes 
of transient behaviour that are sparsely sampled by contemporary observations \citep{dasch2012,2013PASP..125..857T}. Such 
archives are of particular importance for the study of rare, short-lived optical events that may have occurred only once, 
or whose recurrence times are much longer than the duration of modern survey programs.

Among the most unusual cases reported from archival imaging is the Triple Transient identified from the first Palomar 
Observatory Sky Survey (POSS-I), \citet{2024MNRAS.527.6312S}. In that event, three convincing point-like sources of 
approximately 15th magnitude were reported on a single POSS-I E red-sensitive exposure but were absent from the POSS-I O 
blue-sensitive matching exposure obtained about 50 minutes later. No persistent counterparts were identified at the 
reported positions, and deep modern follow-up imaging likewise failed to recover any sources to substantially fainter 
limits \citep{2024MNRAS.527.6312S}. The combination of high apparent brightness, compact multiplicity, clear, stellar-like 
morphology, and non-recurrence makes this event difficult to accommodate within conventional classes of known astrophysical 
transients.

The reported triple transient is not an isolated case in the recent archival-transient literature, but rather forms part of 
a broader programme of searches for appearing, disappearing, and otherwise anomalous sources in historical imaging data. 
The VASCO project (Vanishing and Appearing Sources during a Century of Observations) was initiated to identify objects 
present in older photographic catalogues but absent, altered, or otherwise exceptional in modern surveys, with the broader 
aim of probing rare astrophysical transients and constraining unconventional manifestations of variability 
\citep{2020AJ....159....8V, 2022MNRAS.515.1380S}. As part of that effort, \citet{2021NatSR..1112794V} examined nine 
apparently simultaneous transients recorded on a 1950 POSS plate, thereby drawing attention to a class of short-duration 
optical anomalies whose physical interpretation remains unsettled. More generally, these studies have underscored both the 
scientific potential and the forensic difficulty of archival transient work, where conclusions must often be drawn from a 
small number of exposures obtained with heterogeneous instrumentation and subject to plate-specific, survey-specific, and 
digitization-related systematics.

Accordingly, the status of the triple transient remains ambiguous. Explanations proposed in the literature span a wide 
range, including plate defects or emulsion artifacts, brief optical flashes, reflections or glints from artificial or 
natural near-Earth objects, and more speculative astrophysical scenarios such as the lensing of a rapidly varying 
background source \citep{2021NatSR..1112794V, 2024MNRAS.527.6312S, 2024RASTI...3...73H} or even Unidentified Anomalous Phenomena (UAPs). At present, no single 
interpretation accounts naturally for all of the reported properties of the event. This ambiguity makes independent 
archival tests particularly important. If transient signatures consistent with the reported field can be identified in 
other plate collections, observed with different telescopes, plate series, emulsions, and reduction procedures, such 
detections would strengthen the case that at least some of these anomalies are not unique to a single survey or plate-
production pipeline or are even ''one time events". Conversely, a lack of comparable evidence in independent archives would 
also be informative, as it would help delimit the range of viable explanations.

The Digital Access to a Sky Century at Harvard (DASCH) project, \citet{dasch2012}, provides a natural framework for such an 
independent test. \texttt{DASCH} is digitizing and photometrically calibrating the \texttt{Harvard College Observatory (HCO)} plate 
collection, thereby providing access to a century-scale diverse record of the optical sky that is independent of POSS in 
instrumentation, observing history, observatory, strategy, and plate types. The temporal depth and sky coverage of \texttt{DASCH} 
make it well suited for investigating whether the field of the reported triple transient contains analogous candidate 
events, precursor activity, recurrent behavior, or other sources of confusion that may bear on the interpretation of the 
original detection. Even if a strict recovery of the 1952 event is not possible, a systematic search of the same field in 
an independent archival data set can constrain the long-term variability environment and provide context for evaluating 
candidate short-duration phenomena.

In this work, we examine the immediate field surrounding the reported coordinates of the Triple Transients using the \texttt{DASCH} 
archive together with 10 equivalent blank fields in the surrounding region chosen from the original Palomar transient field 
imagery. The aim was to identify and assess candidate transient detections in the expected region and to evaluate their 
possible relationship to the original POSS-I event. We do not assume `a priori' that any candidate found in \texttt{DASCH} 
constitutes a direct recovery of the 1952 transient. Rather,  the present study is treated as an independent archival 
investigation of whether the phenomenology associated with the triple-transient field is reproducible beyond the original 
Palomar material. In this sense, the problem is not solely whether the specific 1952 event can be re-detected, but whether 
the surrounding field exhibits evidence for similar transient behavior in a separate and methodologically distinct and 
diverse plate archive.

\section{Databases and software}

The \texttt{DASCH DR7} photographic plate archive \citep{2025arXiv250112977W} was investigated using $20'\times20'$ image cut-outs that covered the 
position of the Triple Transients, located at coordinates $\mathrm{RA} = 21^\mathrm{h}18^\mathrm{m}10^\mathrm{s}.4$, 
$\mathrm{Dec.} = +50^\circ 22' 43''.4$ (J2000), using the \texttt{daschlab} toolkit \citep{williams_2024_14574817}. 14,457 
plates from \texttt{HCO} covered the field of the Triple Transients, spanning epochs from 1887 to 1989, with varying image depths of 
$B \sim 9.6 - 17.6$ mag. These 14,457 cut-outs, span 35 \texttt{DASCH} plate series: 15 narrow-field series (1,445 cut-outs; 
characteristic plate scales of 60--395.5 arcsec mm$^{-1}$), 14 patrol series (2,909; 574--695.7 arcsec mm$^{-1}$), and six 
meteor-camera series (10,103; 1,160--1,446 arcsec mm$^{-1}$), following the \texttt{daschlab} series classification 
\citep{williams_2024_14574817}. These very diverse plate series encompass heterogeneous optics and cameras, including the 
Bruce Doublet, Cooke, Ross and Zeiss-Tessar lenses, Metcalf optics, Damon patrol cameras, and meteor and aerial cameras; 
their catalogued characteristic apertures range from 0.0254 to 0.60 m. The sample is dominated by series \texttt{ai} (7,513 
cut-outs), \texttt{ac} (2,221), and \texttt{fa} (2,137), together accounting for 82.1\% of the cut-outs. The intrinsic 
properties of three plates that show transient detections are shown in Table~\ref{tab_plate}.

\input{Table_1}

\section{Data Processing and Candidate Selection}
\label{sec:selection}

\subsection{Image Processing and Astrometric Calibration}
To search for Triple Transients candidates in a reproducible way, we applied a robust, systematic, image-processing and 
candidate-selection pipeline to
the 14,457 available \texttt{DASCH} cut-outs from 35 photographic plate series that cover a small but consistent area in and around the 
Triple Transients position, to identify plausible transient signals and compare their
occurrence with any potential transients detected in ten nearby Palomar-blank fields of the same angular size. The consistent 
analysis comprised source extraction, astrometric refinement, image-specific
empirical PSF construction, and a well-tested image detection search algorithm using source signal and morphology
criteria at the target and control positions. Of course we do not exclude the possibility that real astrophysical transients 
may arise within the putative blank fields themselves over such long, if sparsely sampled, timescales.

For each cut-out, we estimate the spatially varying background with a 
two-pass \texttt{Photutils} \texttt{Background2D} model \citep{photutils}, using 64-pixel 
boxes, with angular size of the pixels $1.44 \space arcsec/pixel$. 
For the initial fit, we mask the invalid pixels and pixels that 
exceeded three times the global noise. We then used the first-pass residuals 
to identify additional pixels with residuals  three times above the local 
RMS, expanded this mask by two pixels to include source wings, and refit 
the background on the original image. The final background-subtracted 
image was used for subsequent analysis. The initial source catalogs were 
extracted at $5\,\sigma$, with a minimum of five connected pixels, which 
were intended to limit the detections of isolated noise excursions in the 
catalogs used for astrometric matching and PSF construction. We deblended 
overlapping detections using 32 isophotal thresholds and a contrast of 0.001. Source 
catalogs were produced for 14,410 individual cut-outs from the selected \texttt{DASCH} exposures 
from the Palomar transient and 10 blank field regions. Forty-six cut-outs were rejected as 
more than half of their pixels were invalid, and one cutout was rejected with non-positive robust noise.

For the astrometric calibration, we refined the astrometry of each cut-out with 
a translation-only adjustment to its initial WCS, in order to address the local positional offset, using Gaia DR3 positions 
propagated to the plate epoch \citep{2023A&A...674A...1G}. The Gaia DR3 reference stars were in the $8 \leq G \leq 17.5$ range, avoiding the brightest and faintest catalog 
sources for reliable astrometry. In addition, plate detections with peak 
S/N $\geq 4$ were considered as anchors to reduce centroids contamination. 
We required at least three pairs within 2.5 pixels and 
a translation residual RMS no larger than 1.5 pixels. This yielded accepted 
translations for 4,505 of the 14,410 cut-outs ($\sim31\%$), highlighting the generally poor quality of much 
of the \texttt{DASCH} plate archive.

\subsection{Empirical PSF Construction}

For each cut-out with an accepted astrometric translation, we used Gaia DR3
XP synthetic Johnson--$B$ photometry \citep{2023A&A...674A...2D} to identify 
stellar references for an image-specific empirical PSF (ePSF). The XP photometry 
was used only for reference-star selection and not to calibrate the historical 
plate fluxes. We required $B_{\rm XP}<16$ mag, a positive and finite XP flux, and 
a formal $B$-magnitude uncertainty no larger than 0.15 mag, thereby favoring 
bright reference stars with well-measured photometry. We required Renormalized Unit Weight Error,
(RUWE) to be $\leq 1.8$ when available and excluded sources flagged as duplicated
in Gaia. RUWE measures the consistency of the Gaia astrometric solution, with 
large values commonly indicating unresolved image multiplicity or a poorly fitted 
source \citep{2021A&A...649A...2L}. 

Eligible Gaia reference stars were assigned to plate detections within
3.5 pixels after applying the WCS translation. Plate detections were required
to have peak S/N $\geq3$, an FWHM between 1 and 20 pixels, and no neighbouring
detection within 6 pixels. We excluded detections affected by
the image boundary, anomalously large segments, or possible image saturation. These 
criteria reduce contamination by blended stars and plate defects. 

For each accepted reference, we extracted a $25\times25$ pixel image cut-out,
subtracted the median value along its border, recentered the source to
subpixel precision, clipped negative residuals, and normalized the cut-out to
unit flux. The processed cut-outs were combined using the \texttt{Photutils}
\texttt{EPSFBuilder}. A cut-out passed the PSF-construction stage when it had
an accepted WCS, at least three usable training stars, and a successfully
constructed finite and normalized ePSF, a positive FWHM, and a peak not located near the cut-out
boundary. These requirements identified cut-outs for which an ePSF could be constructed 
and used in the subsequent search. A total 850
of the 4,505 ($\sim18.9\%$) cut-outs with accepted astrometric translations for the triple transient region passed the PSF construction stage or 850/14,457 i.e. $5.9\%$ of the total available archive.

\subsection{Search at the Triple Transient and Blank Fields}

We first searched the 850 cut-outs that passed the empirical quality control and PSF-construction
stage at the Triple Transients position and then at the ten Palomar-blank positions on the same 
archival plate exposure for evidence of an astrophysical image. 
As shown in Table~\ref{tab:table_search_summary}, 10 Palomar-blank positions 
were selected by visual inspection of the 1952 POSS-I O-band image within 20 arcminutes
around the Triple Transients position, which shows no source in that region.
The POSS-I O-band is a blue-sensitive emulsion-filter 
band combination with a  much deeper limiting magnitude than typical for \texttt{DASCH} data. 
For each plate, the source catalog within $25''$ of each field
center  was searched, retaining initial detections above $3\,\sigma$ with at least five
connected pixels. We adopted this deliberately broad search radius to allow
for residual local distortions not captured by the translation-only WCS
adjustment, centroid shifts caused by unresolved blends at photographic
resolution, and possible proper-motion displacement over the historical
time baseline. The same radius was applied to the Triple Transients and all blank fields. 
Local noise was estimated in a source-masked annulus from $30''$ to 
$50''$ around each field center given the modest angular resolution of most \texttt{DASCH} plates. For each 
detection, we measured the signal-to-noise 
ratio in a circular six-pixel aperture radius. We retained a candidate only 
if its peak S/N was at least 4 and its aperture S/N was greater than 30. We also
required it to pass the area, edge, and saturation checks; have complete
valid coverage of the morphology and ePSF cut-outs; and have an ePSF--cut-out
correlation of at least 0.70. The source-stamp to the plate-specific ePSF FWHM ratio had to be
between 0.70 and 1.30, and the absolute ellipticity difference could not
exceed 0.26 (the nominal 0.25 limit plus the 0.01 numerical tolerance).
These criteria require a measurable signal with a point source morphology consistent
with the plate-specific ePSF, while reducing contamination from incomplete,
saturated, blended, or morphologically inconsistent image detections.

\input{Table_2}

Of the total number of searches performed on the transient field and the ten blank fields, 
(comprising $850 \times (1+10) = 9350$ total searches), 9,340 passed the coverage and noise checks. 
In total, 15 candidate detections were retained after application of our rigorous selection criteria. 
Five of these were at the Triple Transients position and the other ten were spread across the ten 
blank fields. We found no detections in blank fields 3, 4 and 7, one each in fields 5, 6, and 9, two 
each in fields 1 and 2,  and interestingly three in field 8). Table~\ref{tab:table_search_summary}
summarizes the number of detections and, where candidates were present,
the median peak S/N, FWHM, and ellipticity. The tabulated FWHM values are
stamp-derived measurements converted to arcseconds using the \texttt{DASCH} scale of
$1.44''\,{\rm pixel}^{-1}$. 

\section{Visual Inspection and Morphological Assessment}

Following the systematic candidate search pipeline, we visually 
inspected the 5 candidate detections in the transient field as a complementary image-level quality 
check. Although the quantitative selection procedure required adequate signal, valid image 
coverage, and consistency with the image-specific ePSF, they could not fully 
characterize local photographic structure or every plate defect or blend. We therefore 
examined each detection in isolation, the background, and morphology and position 
in the \texttt{DASCH} and approximately FWHM-matched Palomar images. For FWHM-matched Palomar 
images, we measured stellar widths in the native Palomar and
DASCH images using the same elliptical-Gaussian fitting procedure. We then
broadened each Palomar image with a circular Gaussian to approximately match
the median stellar FWHM measured on its corresponding \texttt{DASCH} plate, and
reprojected it onto the corrected \texttt{DASCH} WCS and pixel grid.

\begin{figure*}[htp!]
\centering
\begin{tikzpicture}
    \node[anchor=south west, inner sep=0] (image) at (0,0) 
        {\includegraphics[width=0.3\linewidth]{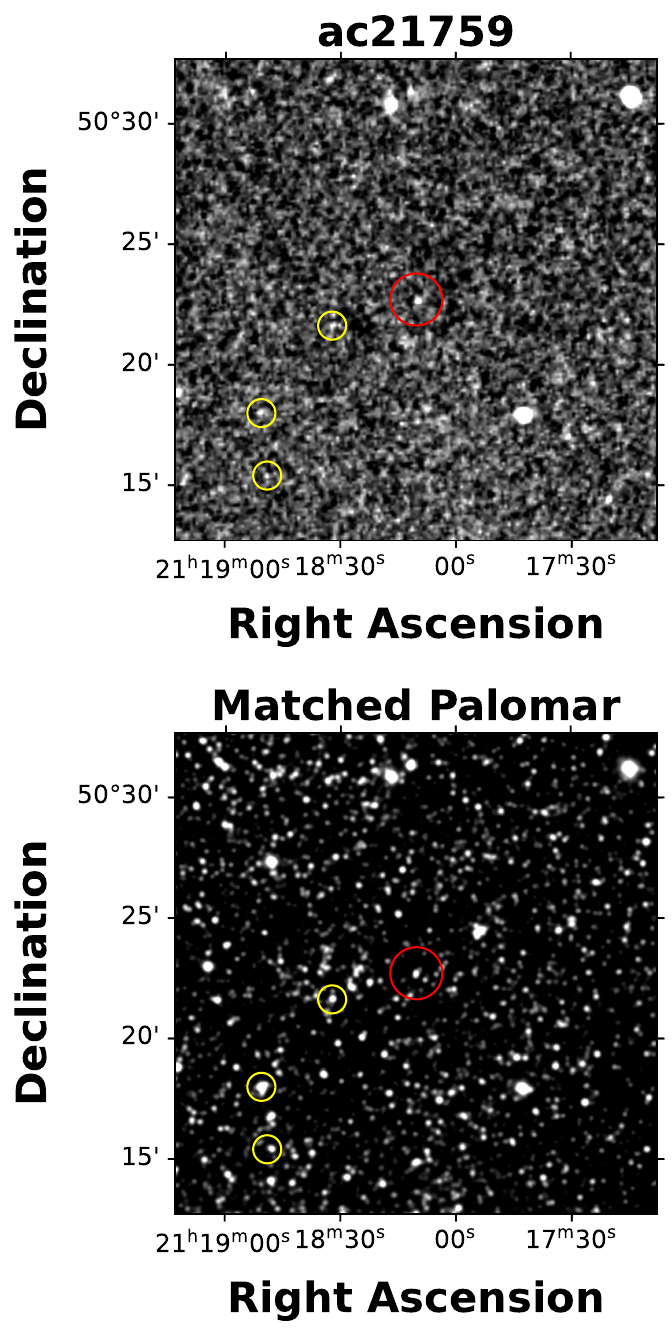}};
    \begin{scope}[x={(image.south east)},y={(image.north west)}]
        \node[anchor=north west, font=\large\bfseries\sffamily] at (0.3,1.005) {(a)};
        \node[anchor=north west, font=\large\bfseries\sffamily] at (0.18,0.5) {(d)};
        \node[anchor=north west, color=yellow, font=\small\bfseries\sffamily] at (0.42,0.81) {1};
        \node[anchor=north west, color=yellow, font=\small\bfseries\sffamily] at (0.4,0.72) {2};
        \node[anchor=north west, color=yellow, font=\small\bfseries\sffamily] at (0.42,0.67) {3};
    \end{scope}
\end{tikzpicture}
\begin{tikzpicture}
    \node[anchor=south west, inner sep=0] (image) at (0,0) 
        {\includegraphics[width=0.3\linewidth]{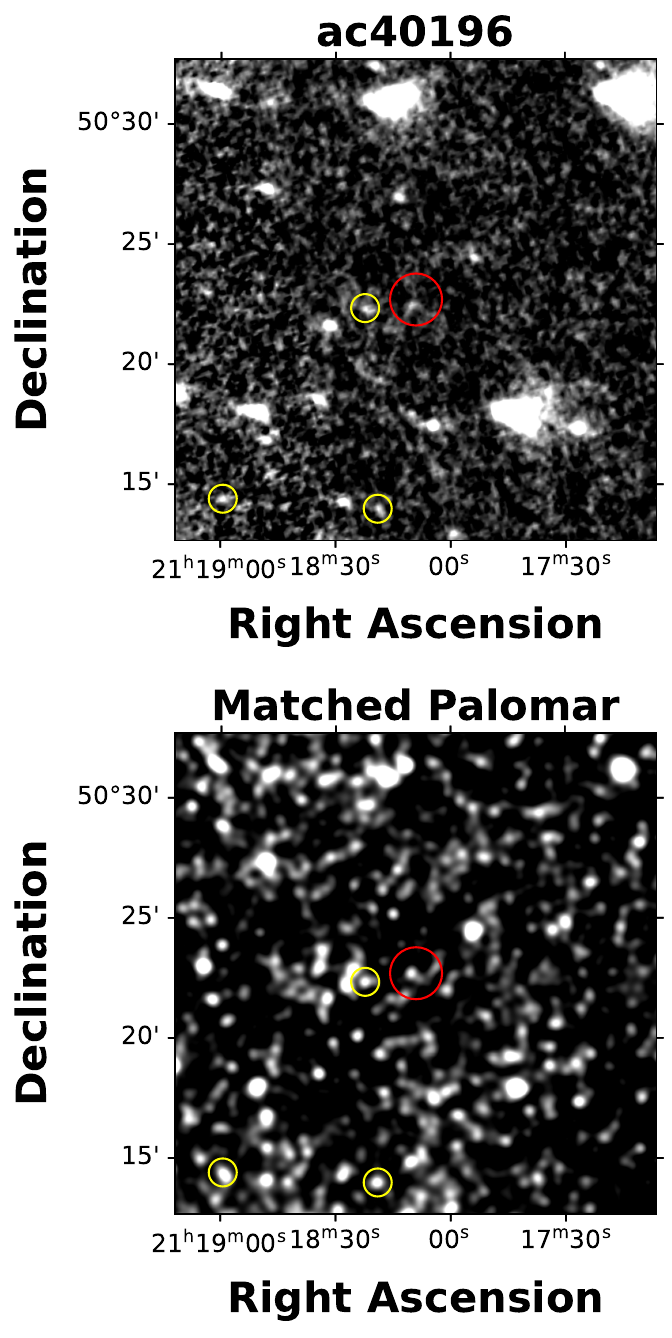}};
    \begin{scope}[x={(image.south east)},y={(image.north west)}]
        \node[anchor=north west, font=\large\bfseries\sffamily] at (0.3,1.005) {(b)};
        \node[anchor=north west, font=\large\bfseries\sffamily] at (0.18,0.5) {(e)};
        \node[anchor=north west, color=yellow, font=\small\bfseries\sffamily] at (0.42,0.80) {4};
        \node[anchor=north west, color=yellow, font=\small\bfseries\sffamily] at (0.35,0.65) {5};
        \node[anchor=north west, color=yellow, font=\small\bfseries\sffamily] at (0.57,0.635) {6};
    \end{scope}
\end{tikzpicture}
\begin{tikzpicture}
    \node[anchor=south west, inner sep=0] (image) at (0,0) 
        {\includegraphics[width=0.3\linewidth]{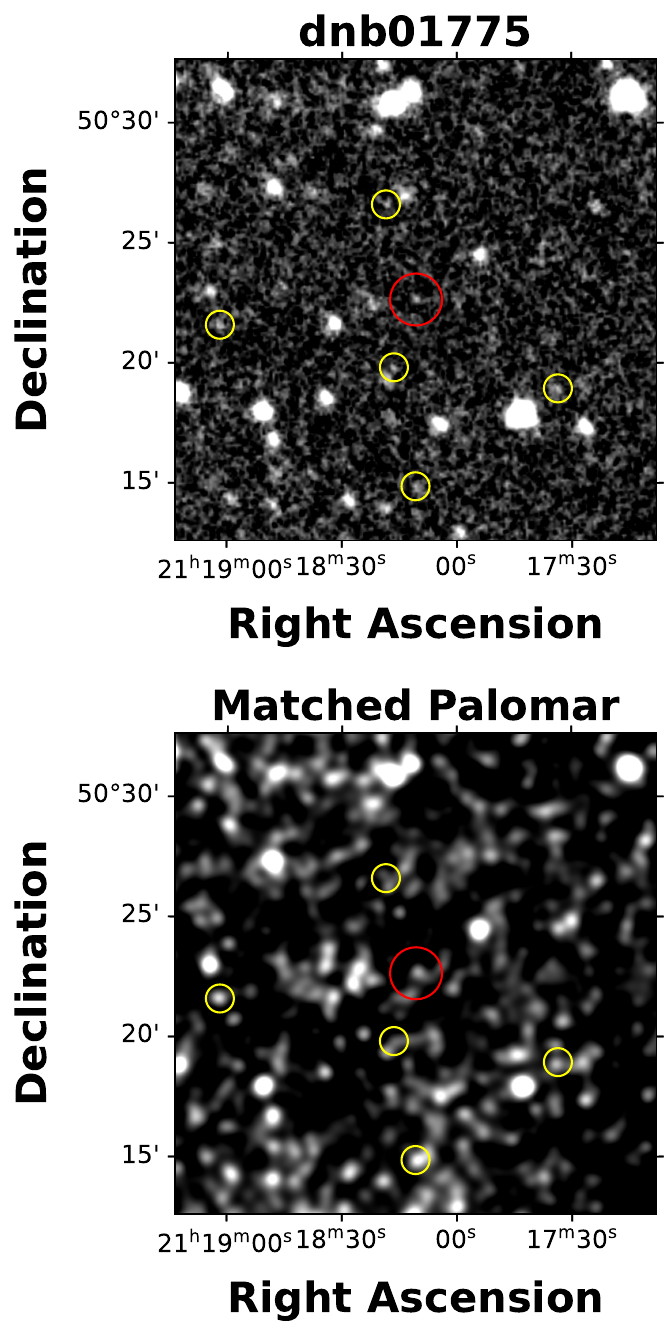}};
    \begin{scope}[x={(image.south east)},y={(image.north west)}]
        \node[anchor=north west, font=\large\bfseries\sffamily] at (0.3,1.005) {(c)};
        \node[anchor=north west, font=\large\bfseries\sffamily] at (0.18,0.5) {(f)};
        \node[anchor=north west, color=yellow, font=\small\bfseries\sffamily] at (0.3,0.75) {7};
        \node[anchor=north west, color=yellow, font=\small\bfseries\sffamily] at (0.85,0.72) {8};
        \node[anchor=north west, color=yellow, font=\small\bfseries\sffamily] at (0.5,0.9) {9};
        \node[anchor=north west, color=yellow, font=\small\bfseries\sffamily] at (0.62,0.65) {10};
        \node[anchor=north west, color=yellow, font=\small\bfseries\sffamily] at (0.59,0.745) {11};
    \end{scope}
\end{tikzpicture}
\caption{Intensity plots of the \dasch transient candidate plates (a, b, c), in comparison with FWHM-matched Palomar plates (d, e, f) similar to the \dasch plate scale, showing the transients regions. The red circle indicates a reference area across all plots centered on the sky coordinates of the Triple transient RA = $319.543333~deg$, Dec = $50.3787222~deg$. Yellow circles indicate the comparison stars on both the \dasch and \texttt{Palomar} plates. The Comparison Star details is shown in Table~\ref{tab:comparison-stars}.}
\label{tile}
\end{figure*}

In the visual review, we selected ac21759, \texttt{ac40196} , and \texttt{dnb01775} as the three most convincing
candidates in the Triple Transients field for detailed follow-up. 
Their signals appeared isolated and
stellar-like in the \texttt{DASCH} images, at positions consistent with the target
region, and were less obviously affected by plate defects or structured
background than the other inspected candidates. Fig.~\ref{tile}
shows the \texttt{DASCH} images and their corresponding Gaussian-FWHM-matched
Palomar red images; the red circle marks the target-centered comparison
region, while the numbered yellow circles indicate the comparison stars
listed in Table~\ref{tab:comparison-stars}. We additionally inspected the 
nearest available preceding and following \texttt{DASCH} cut-outs with valid coverage 
at each candidate position and found no comparable source-like signal at those 
coordinates. Within the differing depths and cadence of the archive, all 
three therefore remain isolated single-epoch candidate detections. We also applied 
the same follow up visual checks to all candidate image detections in the 10 blank fields. This resulted in selection of only three of the ten detections as most convincing for subsequent examination: ac32337 in Field 1 and ac32932 and ac36701 in Field 8. Although this is a more subjective follow-up source selection step after the automated image selection process employed it is based on 40 years of experience with photographic image assessments by the second author.

\input{Table_3}

\subsection{Profiles of the Best Candidates}

To test the spatial morphology of the final selected transient candidates, we extracted
one-dimensional east--west and north--south profiles from the original 
DASCH images. For each source, the signal was sampled uniformly from $-15''$ 
to $+15''$, summing raw pixel values across a strip perpendicular to the 
profile direction. The candidates were compared with example sources having 
one-to-one associations between the \texttt{DASCH} and resolution-matched Palomar
catalogs, as shown in Table~\ref{tab:comparison-stars}, and their positions 
are also indicated in the Fig.~\ref{tile}.

\begin{figure*}[htp!]
\centering
\includegraphics[width=0.8\linewidth]{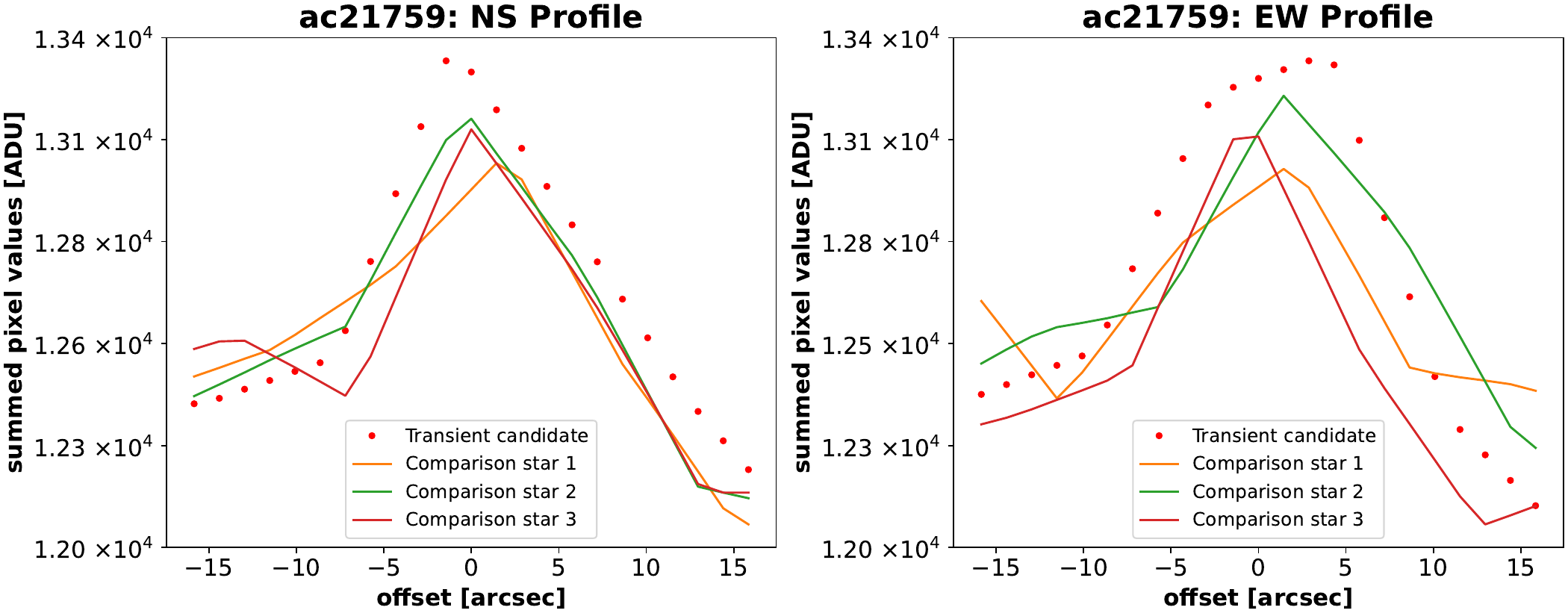}
\includegraphics[width=0.8\linewidth]{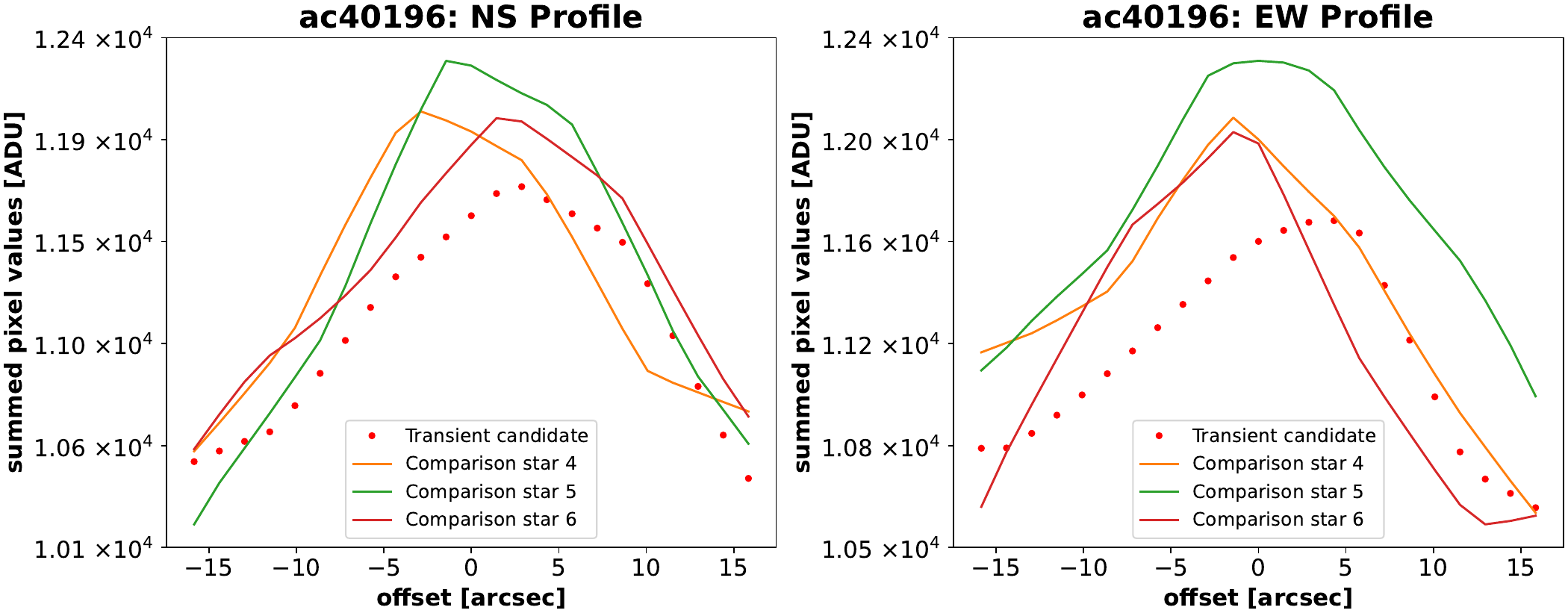}
\includegraphics[width=0.8\linewidth]{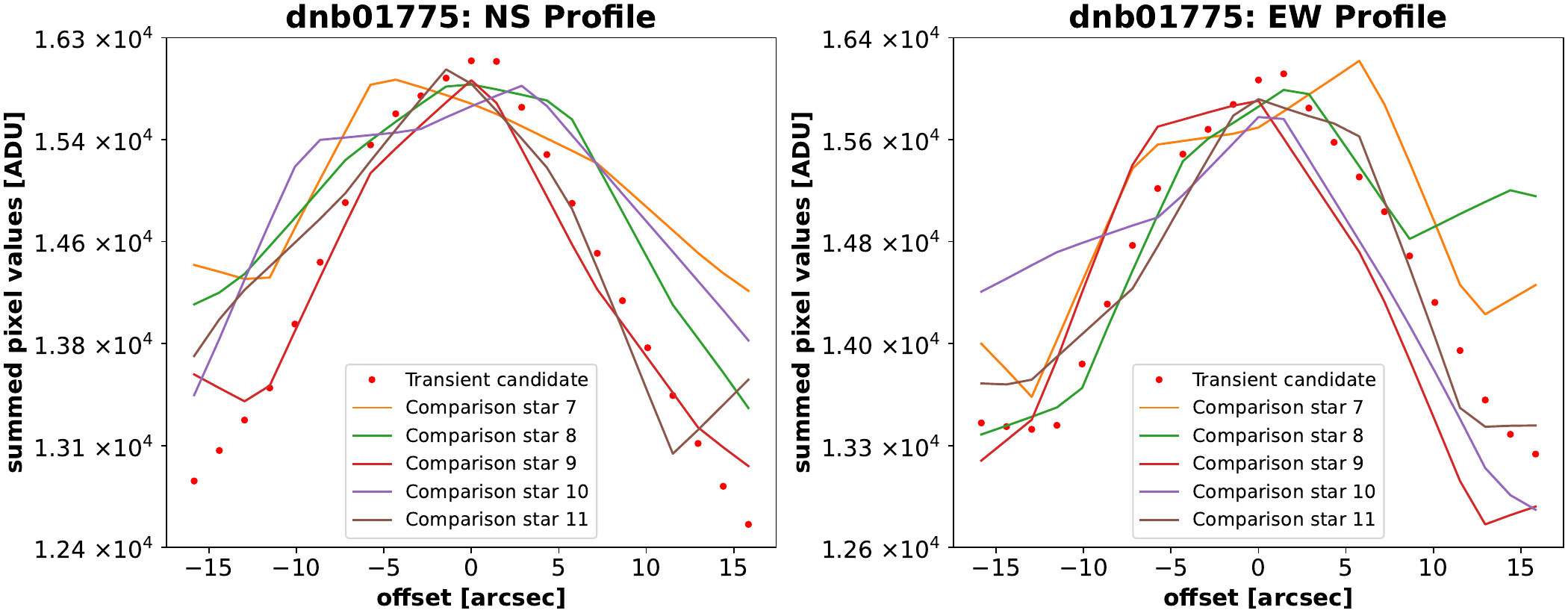}
\caption{North–south (left) and east–west (right) profiles of the Triple Transients candidate in the three best \texttt{DASCH} detections: \texttt{ac21759} (top), \texttt{ac40196}  (middle), and \texttt{dnb01775} (bottom). Red points represent the transient candidate, while colored curves show selected comparison stars measured on the same plate. The x-axis gives the angular offset from the adopted source center, increasing toward the north or east; the y-axis is the logarithmic scaled sum of the original digitized scan values over a narrow strip perpendicular to the profile direction. The candidate exhibits a centrally peaked profile in both directions across all three plates, broadly resembling those of other stellar sources.}
\label{profiles}
\end{figure*}

Figure~\ref{profiles} shows the direct strip-summed profiles for Triple Transient
candidates from the three best \texttt{DASCH} detections. The candidate signal of ac21759, 
ac40196, and \texttt{dnb01775} are centrally peaked near zero offset and declines on
both sides in both the east--west and north--south directions. The candidate
profiles overlap the central portions of the matched-reference profiles and
have comparable widths, while their outer-profile fluctuations remain
within the scatter of the reference sources. None shows an obvious isolated
spike, broad plateau, or strongly one-sided wing that would suggest a
dominant background fluctuation or plate defect. Differences in peak
amplitude and small-scale structure are expected as the direct profiles
retain the sources' different total brightnesses, local sky level, photographic 
grain, and other plate structure. This agreement indicates that the three candidate 
signals have spatial profiles compatible with those of ordinary stellar sources on the same plates giving confidence in their veracity. The remaining 3 blank field transient candidates were likewise compatible with verified real stellar images (Appendix~\ref{app:blank_morphology}).

\section{Photometric Analysis of the Selected Plates}
After completing the pipeline search, visual review and morphological assessment, we performed a
separate follow-up photometric analysis of \texttt{ac21759}, \texttt{ac40196}, and \texttt{dnb01775}. Standard astronomical source extractor software \texttt{SExtractor} \citep{1996A&AS..117..393B}, is used for image analysis of the transient plates. For all transient plate images, optical source patterns with $\geq3$ pixels above the threshold and a detection threshold above $3\sigma$ are identified. To deblend nearby overlapping sources, 64 sub-thresholds with a minimum contrast parameter of 0.00025 are considered. For each extracted source, aperture photometry is performed within a 2.5-pixel radius and source flux is calculated. The \texttt{Ellipticity} and \texttt{Elongation} for each source are also calculated in order to understand the effect of the astronomical sources on the photographic plates. In Table~\ref{tab_phot}, source extractor results are reported. The separation is also calculated for the location of the transient sources relative to the Palomar transient's source position.
Using \texttt{VizieR catalogue access tool, CDS} \citep{vizier2000} of Strasbourg, France; from the \texttt{AAVSO} archive \citep{1993Ap&SS.210..137P}, the standard stars, along with their Johnson B magnitudes, associated with the SExtractor-identified optical sources are extracted. With the Johnson-B magnitudes of the standard stars, the magnitude of the transient source is calculated.
During magnitude calculation, aperture photometry within a 2.5-pixel radius is performed for all the known stars and the transient object.
The \texttt{SExtractor} is used to calculate Johnson B mags for the transient objects, and they are reported in Table~\ref{tab_phot}. Using the \texttt{Astropy Package Photutils}, the aperture photometry and the transient magnitude calculation are repeated for each case, and these magnitude values are reported as Photutils B-mag in Table~\ref{tab_phot}. In this table, the separation of the \texttt{SExtractor}-identified optical source corresponding to the Triple transient from the sky coordinates reported by the Palomar transient is calculated and reported. It is the offset of the re-detected Palomar transient in \texttt{DASCH} archival plates from the reported sky coordinates of the transient in \citet{2024MNRAS.527.6312S}. Moreover, Table~\ref{tab_phot} lists each candidate's offset from the three Palomar components. The nearest component is P2 for
\texttt{ac21759} ($4.26''$) and P3 for \texttt{ac40196} ($9.51''$)
and \texttt{dnb01775} ($3.36''$). The astrometric residuals following
the field-center offsets are the radial RMS residuals of the Gaia
reference stars after the WCS translation. Here, in order to understand the plate resolution of the \texttt{DASCH} plates, the minimum distance between 2 \texttt{SExtrtactor} identified sources and the HWHM (half of FWHM) of these 2 sources are reported in Table.\ref{tab_phot} as \texttt{AA}. It is the calculation of the nearest 2 sources resolved by \texttt{SExtractor} in each plate and their FWHM comparison. The angular separations among the three
Palomar components ($4.46''$--$9.40''$) are comparable to or
smaller than the mean source FWHMs measured on the three DASCH
plates ($9.25''$--$24.51''$). Consequently, multiple components
could appear as a single blended source with a displaced centroid. Interestingly, the measured position of \texttt{dnb01775} lies
within the triangle formed by the three Palomar components,
as would be expected for an unresolved blend of these images.

\input{Table_4}

\subsection{The Stellar Sensitivity Correlation Diagrams}

\begin{figure*}[htp!]
\centering
\includegraphics[width=0.5\linewidth]{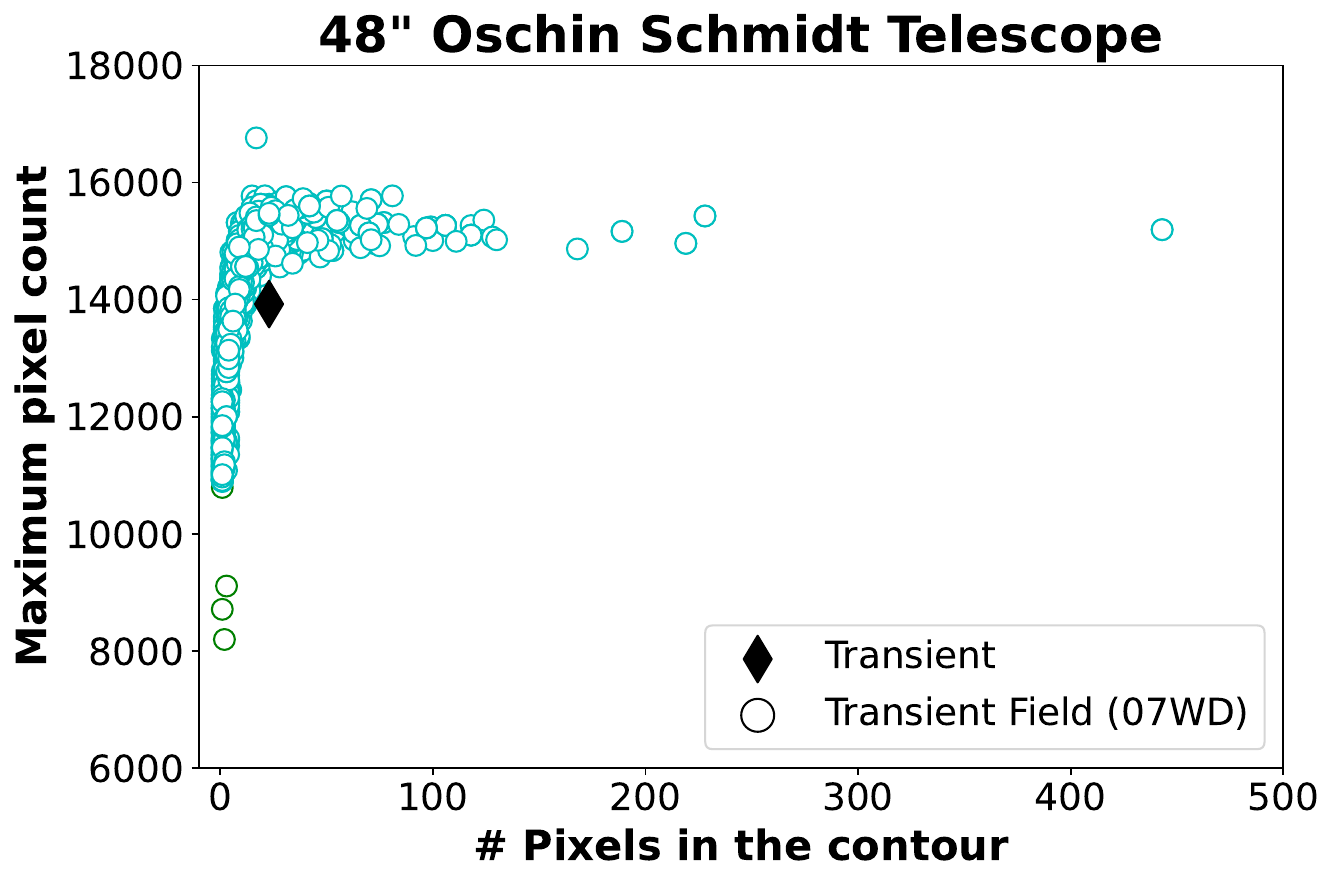}
\caption{Stellar sensitivity of Gaia DR3 sources with $G<16$ mag in the Palomar Red Image. The data points for the transient field are represented by circles. The transient data point is depicted by a diamond symbol. The color code for stellar detection sensitivity is as follows: green:$3\sigma$, cyan:$5\sigma$. There is no $2\sigma$ correlation points in this image}
\label{stars_R}
\end{figure*}

\begin{figure*}[htp!]
\centering
\includegraphics[width=0.32\linewidth]{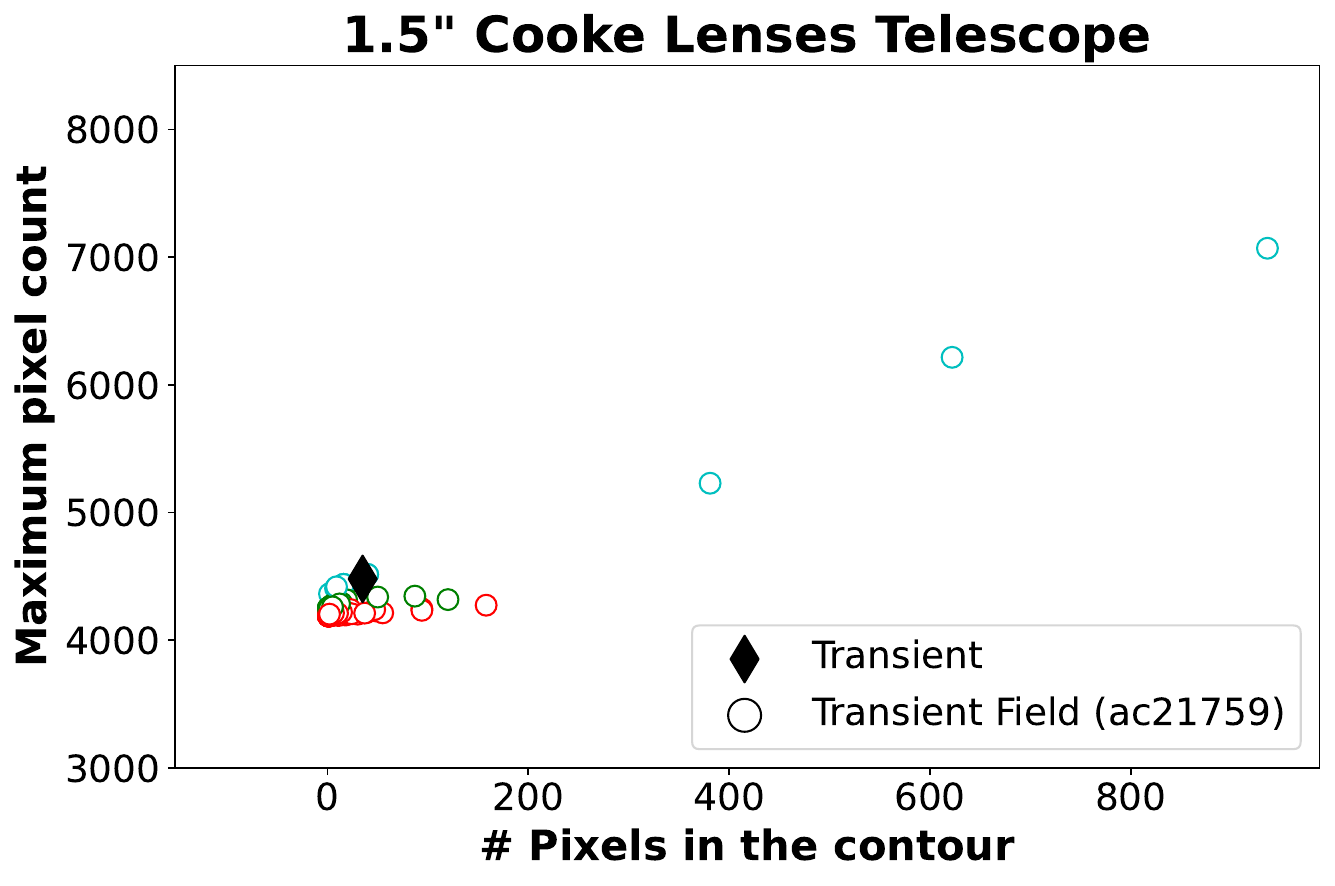}
\includegraphics[width=0.32\linewidth]{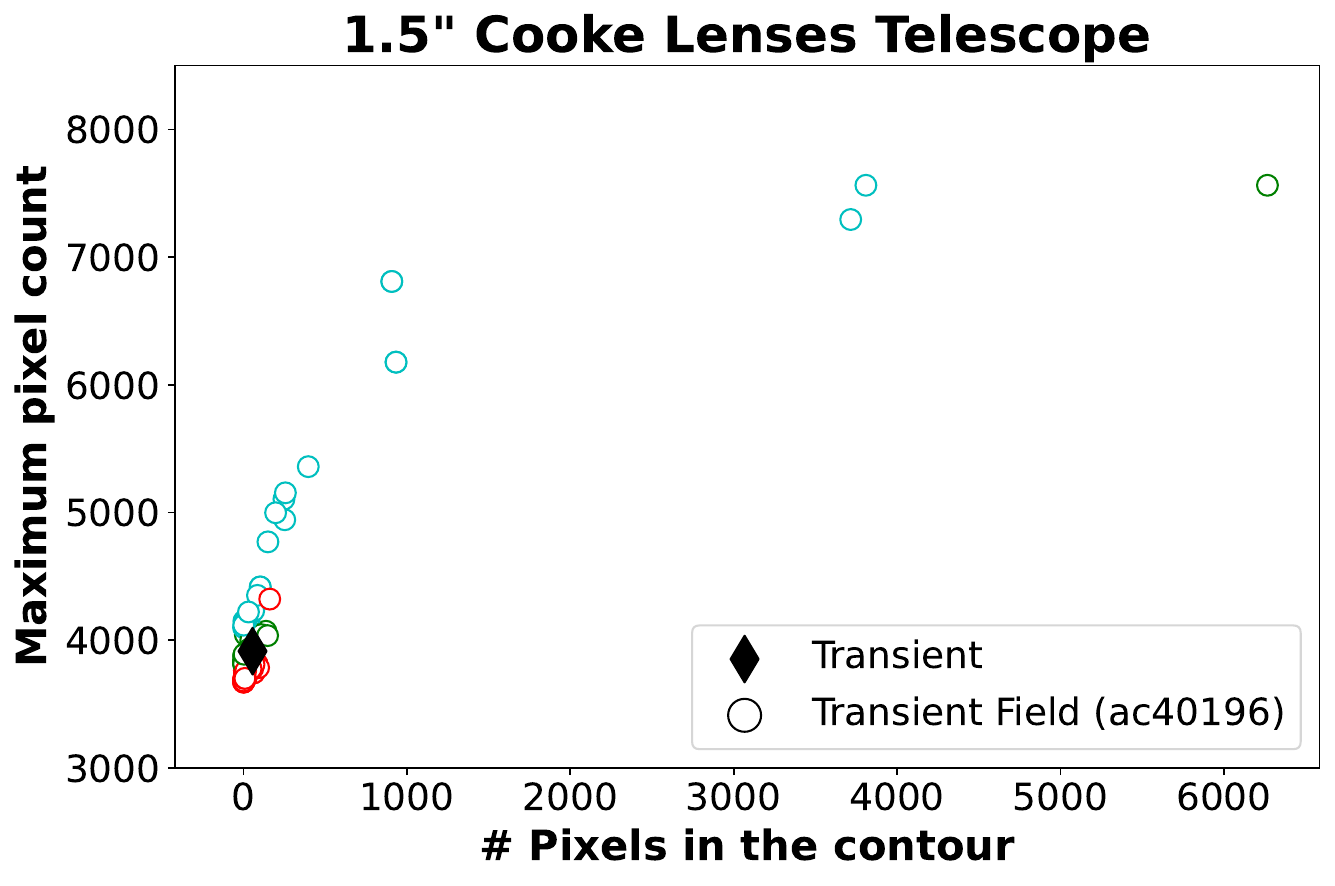}
\includegraphics[width=0.32\linewidth]{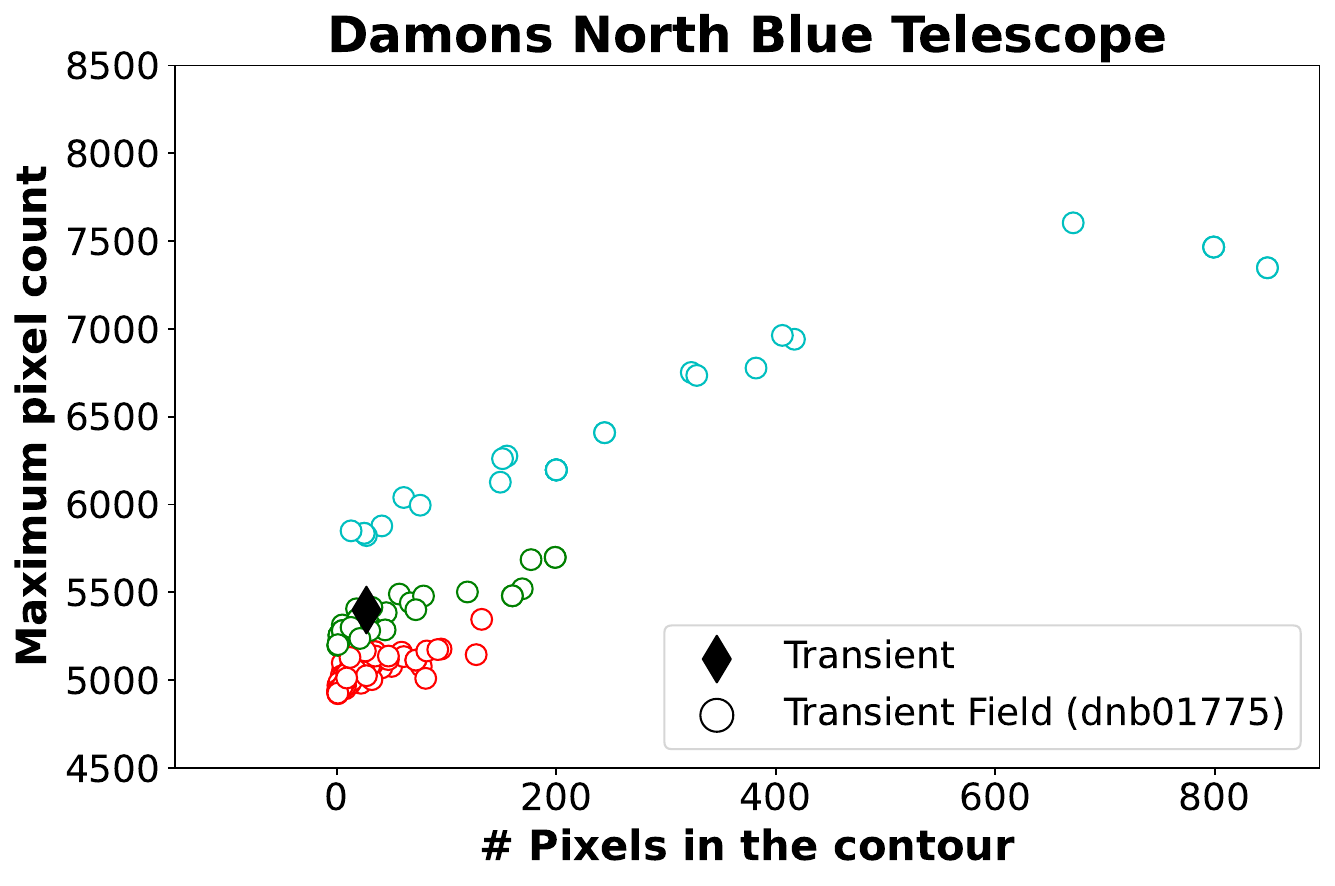}
\caption{Stellar sensitivity of Gaia DR3 sources with $G<16$ mag in \texttt{DASCH} candidate images. The data 
points for the transient field are represented by circles. The transient data point is depicted by a 
diamond symbol. The color code for stellar detection sensitivity is as follows: red:$2\sigma$, 
green:$3\sigma$, cyan:$5\sigma$.}
\label{stars_B}
\end{figure*}

With the help of \texttt{Astroquery}, the \texttt{GaiaDR3} catalog is accessed, and the stars 
brighter than 16~G-mag on the image cut-outs are listed. Then, using \texttt{scikit-image}, the 
2$\sigma$, 3$\sigma$, and 5$\sigma$ contours of the image plate cut-outs are calculated, and the 
GaiaDR3 stars associated with the contours are identified. The correlation between the number of 
pixels within those contours and the peak pixel intensity within them is plotted for $2\sigma$, 
$3\sigma$, and $5\sigma$ contours and shown in red, green, and cyan, respectively. The correlation 
plot in the R-band of the triple transient is shown in Figure~\ref{stars_R}.   
The black diamond shows the transient. A similar analysis of the \dasch transient plates for 
individual three Palomar transient candidate detection plates is also repeated to verify the effect 
of the stellar sources on the photographic plates and the location of the re-detected transient 
candidate in the plate image.  The black diamond shows the transient contour on the images. These B-
band correlation results are shown in Figs.~\ref{stars_B}.

Given the quality of the \texttt{DASCH} archive, such analysis implies that the pixels in the 
transient region of selected plates have been exposed to similar lighting conditions as other 
plate regions. Hence, it is unlikely they are caused by defects or unknown 
physical conditions. Moreover, the transients appear with similar photometric 
properties in both R and B bands. 

\section{Results \& Discussion}

\subsection{Statistical Significance of the Transient Search Results}

To estimate whether candidate signals were preferentially found at the
Triple Transients position, we calculated the occurrence fraction as the
number of retained candidates divided by the number of successful
plate--field searches. We found five candidates in 850 searches at the
Triple Transients position ($0.588\%$), compared with ten candidates in
8,490 successful searches across the ten comparison fields ($0.118\%$ per
field on average). Thus, the candidate occurrence fraction at the Triple
Transients position was approximately five times higher than corresponding 
control-field rate.

In addition, we conditioned on the 15 retained candidates, which occurred 
on 15 distinct plates. Under the null hypothesis of an equal candidate rate 
at all 11 searched positions, the probability that any candidate falls at the 
Triple Transients position at least 5 of the 15 candidates is $p=0.0086$, a statistically significant result 
in this exact one-sided test. This indicates an excess of candidates detections
at the Triple Transients position.

\subsection{Morphological Comparison of the Candidate Profiles}

To check the image source morphological agreement between the transient candidates and the 
other sources in the same image we investigated cumulative 
profiles by integrating each background-subtracted profile from the negative to 
the positive offset direction. The plate oriented east--west and north--south curves were 
normalized independently by their own final cumulative net signal, so that the 
last valid point of each curve is unity. This removes the dependence on total
source brightness and emphasizes the fractional distribution of signal
across the profile interval. The reference pool comprised one-to-one positional 
matches between the $3\,\sigma$ \texttt{DASCH} and corresponding FWHM-matched Palomar Blue source
catalogs, we further restricted the references to those with background-subtracted \texttt{DASCH} peak
signals within a factor of two of the candidate. 

\begin{figure*}[htp!]
\centering
\includegraphics[width=0.8\linewidth]{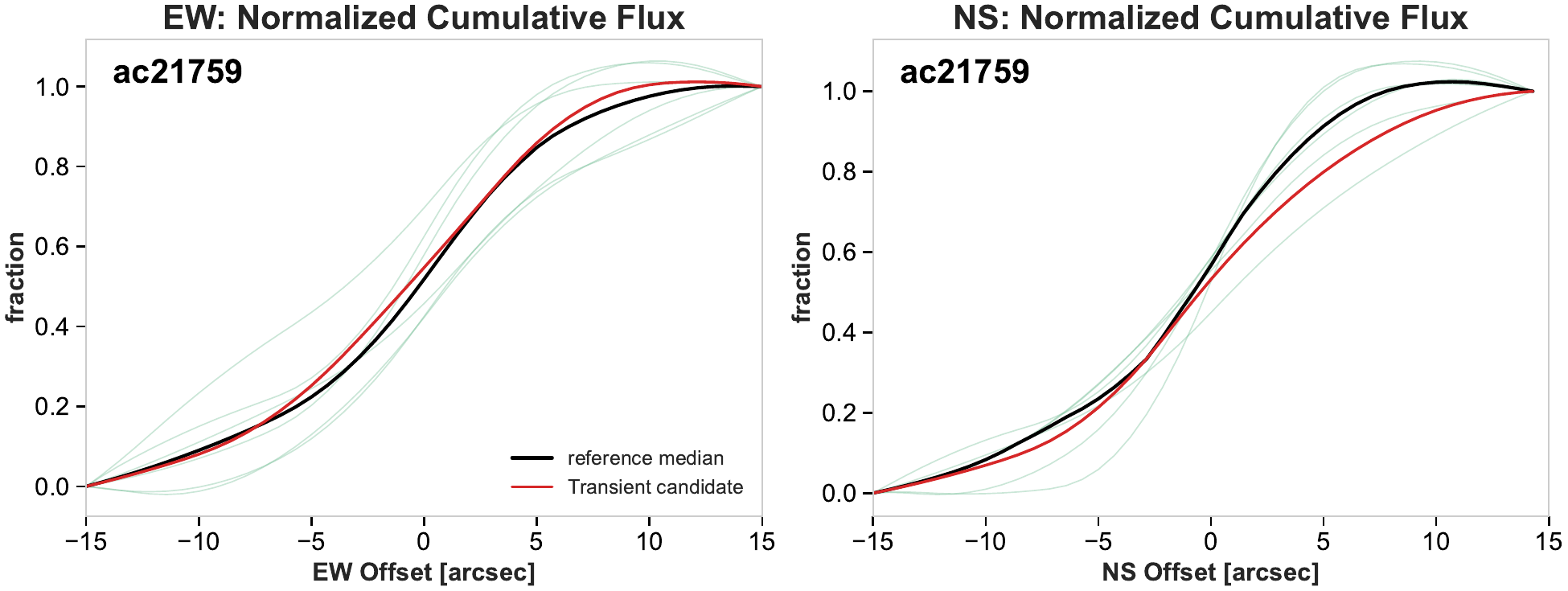}
\includegraphics[width=0.8\linewidth]{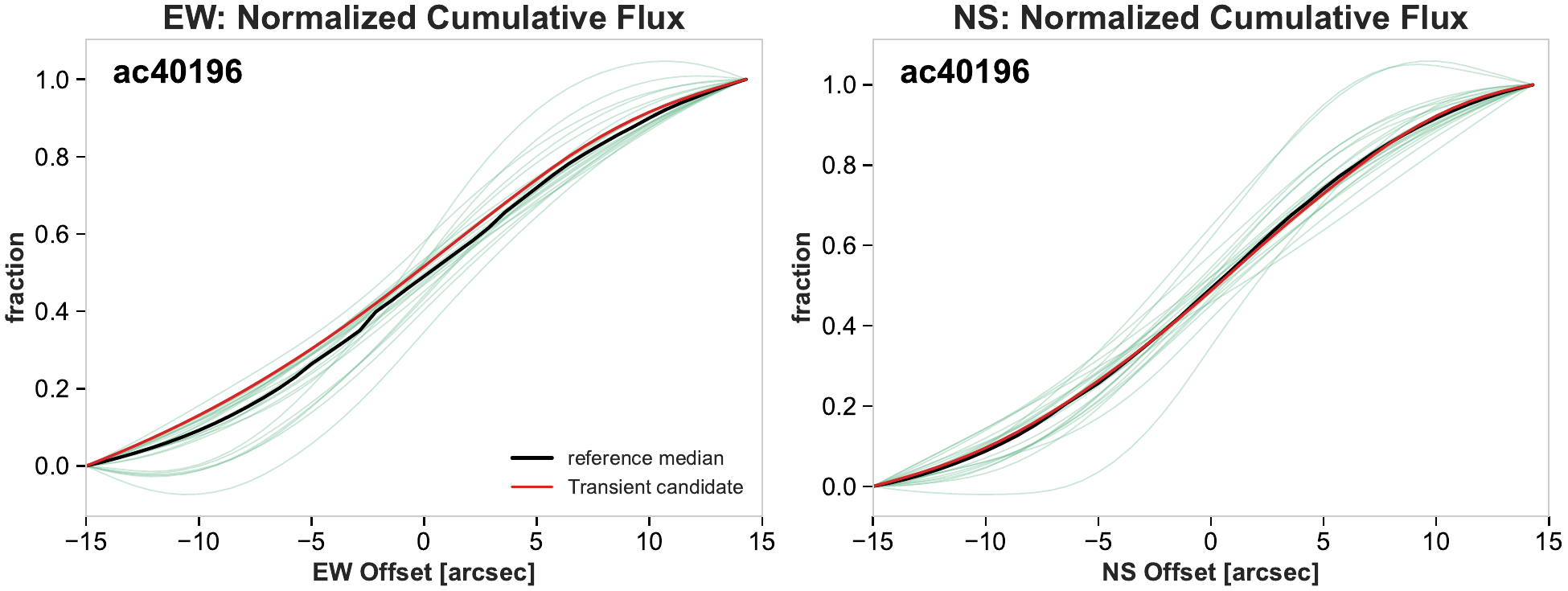}
\includegraphics[width=0.8\linewidth]{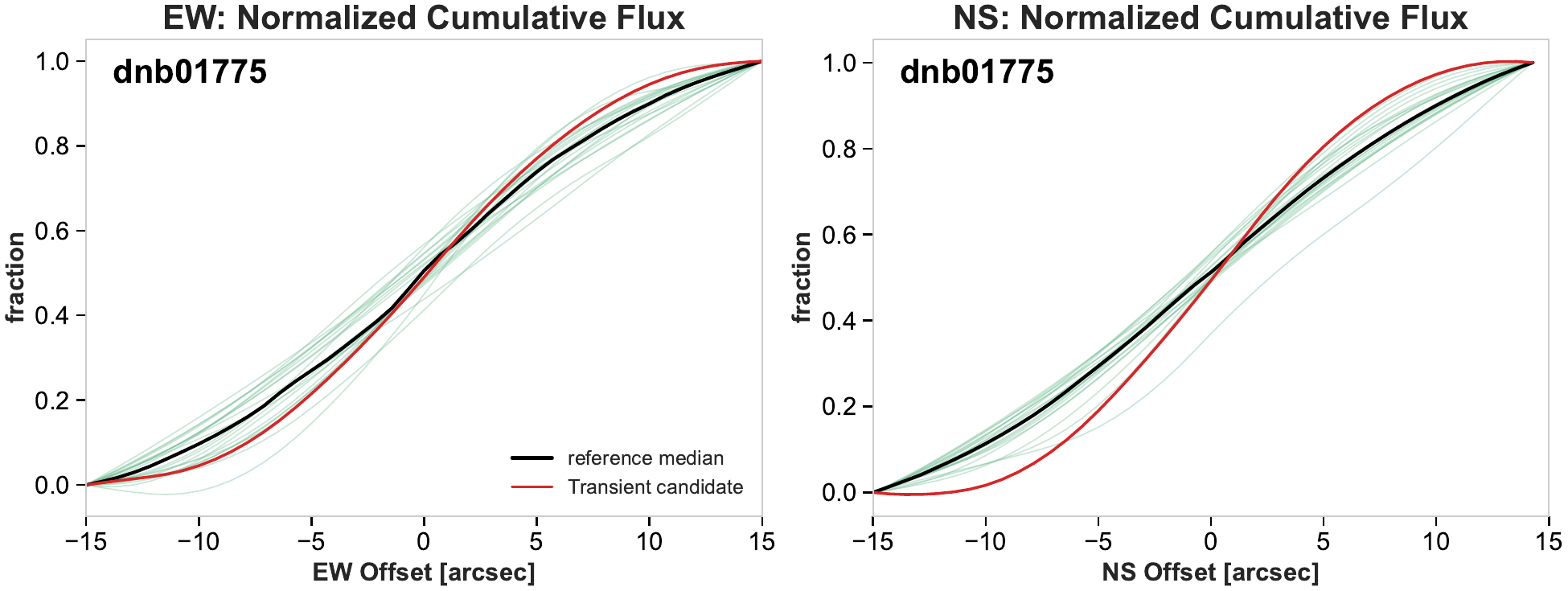}
\caption{Normalized cumulative-flux profiles of the transient candidates on plates \texttt{ac21759} (top), \texttt{ac40196}  (middle), and \texttt{dnb01775} (bottom). The left and right columns show the east–west (E–W) and north–south (N–S) profiles, respectively. For each object, the bacskground-subtracted, strip-summed signal was integrated over the fixed interval from \(-15''\) to \(+15''\) and divided by its terminal cumulative flux. The green curves represent brightness-matched, one-to-one matched reference stars on the corresponding plate; the black curve is their median profile, and the red curve is the transient candidate. The \texttt{ac21759} and \texttt{ac40196}  profiles follow their reference medians generally, whereas \texttt{dnb01775} agrees more closely in the east--west direction than in the north--south direction. Quantitative RMS comparisons are given in Table~\ref{tab:profile_rms}. These profiles support compact, source-like morphologies consistent with unresolved stellar sources on their respective plates.}
\label{profile_test}
\end{figure*}

The resulting profiles are shown in Figure~\ref{profile_test}. All of the 3 candidates' profiles 
closely follow the reference median profiles, providing strong evidence that the candidates 
have morphologies compatible with confirmed real sources. For each 
direction, we quantified profile agreement by measuring the RMS deviation of each 
candidate's normalized cumulative profile from the median reference profile. Reference 
deviations were measured relative to leave-one-out medians, and the combined comparison includes 
both profile directions. The empirical rank, $p_{\rm emp}$, locates the candidate's 
deviation within this finite reference distribution. As summarized in Table~\ref{tab:profile_rms}, 
ac21759 and \texttt{ac40196}  have deviations no larger than the median reference deviations 
in both directions. Their combined empirical ranks indicate that their profiles 
are less discrepant than most of the reference profiles. For \texttt{dnb01775}, the east--west 
profile is similarly consistent with the references, but the north--south profile
departs more strongly, resulting in a combined rank of 0.143.
Taken together, the profiles are effectively compatible with compact,
stellar-like plate sources, although the directional difference for
dnb01775 needs caution.

\input{Table_5}

\subsection{Photometric Results of the Best Candidates}

In Fig.~\ref{tile}(a), the intensity plot of the transient candidate detection plate ID \texttt{ac21759} from the 
\texttt{1.5" Cooke Lenses Telescope} is shown. This plate shows the 59 min exposure digitized sky image of the Palomar 
transient region on 1919-08-29. The $20'\times20'$ digitized plate shows a background of 4074 counts with an RMS of 51 
counts. With \texttt{SExtractor}, 324 objects are selected, of which 262 are analysed. On this plate, a significant 
source with an FWHM of 10.5 pixels is identified, at an angular distance of $4.5"$ from the Palomar Triple transient, 
with a peak value $8-\sigma$ above background, and an elongation and ellipticity of 1.06 and 0.05, respectively. After 
aperture photometry, a Johnson-B mag of 11.9 is obtained for this image signal. In Fig.~\ref{tile}(d), a rebinned Palomar 
transient plate similar to \texttt{ac21759}, is shown for comparison. 

In Fig.~\ref{tile}(b), the intensity plot of the transient candidate detection plate ID \texttt{ac40196} from the 
\texttt{1.5" Cooke Lenses Telescope} is shown. This plate shows the 70 minute exposure digitized sky image of the Palomar 
transient region on 1947-04-22. The $20'\times20'$ digitized plate shows a background of 3373 counts with an RMS of 123 
counts. With \texttt{SExtractor}, 194 objects are selected, of which 109 are analysed. On this plate, a significant 
source with an FWHM of 17.6 pixels is identified, at an angular distance of $14.3"$ from the Palomar Triple transient, 
with a peak value $4-\sigma$ above the background, and an elongation and ellipticity of 1.55 and 0.36, respectively. 
After aperture photometry, a Johnson-B mag of 14.3 is obtained for this image signal. In Fig.~\ref{tile}(e), a rebinned 
Palomar transient plate similar to \texttt{ac40196}, is shown for comparison.

In Fig.~\ref{tile}(c), the intensity plot of the transient candidate detection plate ID \texttt{dnb01775} from the 
\texttt{Damons North Blue Telescope} is shown. This plate shows the 36 minute exposure digitized sky image of the Palomar 
transient region on 1977-06-13. The $20'\times20'$ digitized plate shows a background of 4391 counts with an RMS of 252 
counts. With \texttt{SExtractor}, 103 objects are selected, of which 65 are analysed. On this plate, a significant source 
with an FWHM of 11.3 pixels is identified, at an angular distance of $3.4"$ from the Palomar Triple transient, with a 
peak value $4.2-\sigma$ above the background, and an elongation and ellipticity of 1.17 and 0.15, respectively. After 
aperture photometry, a Johnson-B mag of 14.9 is obtained for this image signal. In Fig.~\ref{tile}(f), a rebinned Palomar 
transient plate similar to \texttt{dnb01775}, is shown for comparison.

\subsection{Photometric Context and Possible Origins of the Transient Candidates}

The final three \texttt{DASCH} candidates were detected in the blue band at
$B=11.95\pm0.04$ for \texttt{ac21759} in 1919.66, $B=14.37\pm0.07$ for
ac40196 in 1947.31, and $B=14.96\pm0.07$ for \texttt{dnb01775} in 1977.45. 
Their measured magnitudes span about 3 mag. The earlier POSS-I
observation reported three point-like sources of approximately 15th
magnitude on red-sensitive image, followed by a blue-sensitive
non-detection about 50 minutes later \citep{2024MNRAS.527.6312S}. 
Since the two plates have different passbands, exposure depths, and time-integrated
responses, this comparison does not constitute a same-band light curve.
It nevertheless provides an important indication that the field may
have experienced an unusually rapid or strongly color-dependent optical
event. Also, given the wide difference in angular resolution between the 3 closely spaced Palomar transients and 
their much lower resolutions potential \texttt{DASCH} counterparts the \texttt{DASCH} transients may include more than one transient 
component and could explain the directional difference seen for the \texttt{DASCH} transient for \texttt{dnb01775}.

To try to place some constraints on how long the candidate signals could have persisted,
we examined the nearest preceding and following \texttt{DASCH} exposures
with reported limiting magnitudes fainter than the detections
(Table~\ref{tab:adjacent_deeper_exposures}). Based on these limits,
the neighboring non-detections restrict a single continuous bright
episode to approximately 58 days for \texttt{ac21759} and 193 days
for \texttt{ac40196}. These bounds apply to emission at or above
the detected brightness; fainter activity could have continued
outside these intervals. The temporal constraints are weaker for 
\texttt{dnb01775}. A sufficiently deep \texttt{DASCH} non-detection precedes 
the event by 213.27 days, but no later \texttt{DASCH} exposure meets the same 
depth criterion. The POSS-II blue image shows no counterpart 12.2 yr
later, with limiting magnitude of 22.5 \citep{1991PASP..103..661R}, 
strengthening the evidence for variability without establishing when 
the source faded. For the 1952 POSS-I red event, the neighboring DASCH
non-detections occurred 272.35 days before and 81.66 days afterward.
These observations add historical context, although their
blue-sensitive passbands cannot directly constrain the duration
of the red-band event without an assumption about the source color. 
These constraints support isolated episodes of enhanced brightness,
while allowing both brief flares and outbursts lasting days to months.
The \texttt{DASCH} events therefore need not share the short timescale
suggested by the Palomar red--blue observations.

\input{Table_6}

A stellar flare or superflare is a plausible explanation for an
individual \texttt{DASCH} detection. Magnetic reconnection in a stellar corona can produce a rapid
impulsive release of energy, followed by cooling on minute-to-hour
timescales. The resulting hot continuum is preferentially enhanced at
short wavelengths, so a flare from a normally faint cool star could be
much more conspicuous on a blue-sensitive plate than in quiescence. Large optical 
amplitudes are observed in late-type and ultracool dwarfs, 
including flares exceeding several magnitudes and, in exceptional cases,
more than ten magnitudes in the optical \citep{Kowalski_2010,Davenport_2014,
Schmidt_2014,2016ApJ...828L..22S}. This mechanism is therefore capable of
producing an isolated, compact \texttt{DASCH} detection and could naturally recur
as independent flares from the same star, while three unrelated flares 
are a less natural explanation for the Palomar
triplet. The three sources span $9.4''$ north--south, with pairwise
separations of approximately $4.46''$, $7.05''$, and $9.40''$. They are
not precisely collinear, with the middle source offset by about $3.2''$
from the line joining the outer two. The isolated southern source has a
profile similar to nearby stars and shows no measurable elongation,
whereas the two northern sources are slightly flat-topped, possibly
because of blending \citep{2024MNRAS.527.6312S}. These properties are
consistent with compact point-like detections but do not identify their
physical origin. Their positions do not specifically support a simple
straight-track sequence of glints from one moving object, although they
do not exclude reflections from multiple objects. Three independent flares 
during the same exposure would require a chance
coincidence, making them a less natural explanation for the Palomar
triplet. We have not estimated the probability of this coincidence. 
 
A second possibility is a short optical flash associated with a compact
explosive event. Prompt or reverse-shock optical emission from a
gamma-ray burst can rise and fade on timescales of seconds to minutes,
as demonstrated by GRB 990123 \citep{1999Natur.398..400A}; Other rapidly evolving
optical transients show that unusually fast and luminous optical
variability is physically possible \citep{Ho_2023}. A single
flash would explain a red-plate detection followed by a blue
non-detection more naturally than a long-lived variable star, although
the different passbands must still be modeled before interpreting the
contrast as fading. A multiply imaged flash could, in principle, explain
the Palomar triplet: gravitational lensing would reproduce one short
event as several point-like images with related positions and
brightnesses. This interpretation is attractive because it addresses
the multiple-source morphology, but it requires a suitable foreground
lens, a consistent image geometry and time-delay pattern, and no such
lens has yet been identified \citep{2024MNRAS.527.6312S}. For a recurrent source, a stable lens would reproduce the same
image positions, although time delays and unequal magnifications
could leave only one image detectable in a given exposure.
Among the three DASCH candidates, the measured position
of \texttt{dnb01775} is geometrically consistent with an
unresolved blend of the Palomar triplet (Table~\ref{tab_phot}),
making it particularly interesting in the context of this
hypothesis. Ordinary microlensing
does not provide this explanation because it produces unresolved images
at stellar-lens separations \citep{1986ApJ...304....1P}. 

Specular reflections of sunlight from moving objects have also been
proposed to explain transient-like events on photographic plates
\citep{Villarroel_2022,Villarroel_2025,Doherty_2026}. A rotating reflective
surface or several fragments can produce multiple brief, point-like glints
during one exposure, with source alignments providing a useful diagnostic. The exposure timing in Table~\ref{tab:solar_twilight} provides
additional context. The 1919 \texttt{ac21759} exposure and the
1952 POSS-I red exposure occurred well after astronomical dusk, with
the Sun at least $30^\circ$ below the horizon. The 1947
\texttt{ac40196} and 1977 \texttt{dnb01775} exposures were obtained
near astronomical dawn. A sufficiently high object can remain sunlit after 
dusk, so the timing does not exclude an artificial reflector. However, the 
1919, 1947, and 1952 observations predate the launch of artificial 
satellites, and the deep solar depression during the POSS-I red exposure makes a glint from
a lower-altitude aircraft or balloon unlikely. A satellite glint is
physically possible for \texttt{dnb01775}, observed near dawn in 1977,
but the available timing does not establish the object's
presence or reflection geometry. Artificial reflections therefore remain a
possible explanation for the Palomar triplet. While reflections affects may possibly explain a single occurrence of a transient, it is hard to explain a repeat occurrence in the same location in the astrophysical sky over decades of time.

\input{Table_7}

Photographic emulsion flaws, copying, or scanning artifacts are less favored
by our image-level checks, but remain an important competing explanation,
particularly for the three sources reported on one Palomar plate. A
localized defect can be compact and approximately PSF-like after
scanning, while several defects introduced during one exposure or
copying process can appear as a correlated group. \citet{2024RASTI...3...73H} show
that apparent transient sources on POSS glass-copy material can arise
from plate-provenance and copying effects, while \citet{2021NatSR..1112794V, Villarroel_2022}
discuss related archival-plate anomalies. \citet{busko2026} reports 
coma-like profiles in another POSS-I triplet, consistent with off-axis point sources
imaged through the telescope optics. These studies do not demonstrate that
the present candidates are artifacts. Rather, they show why a
stellar-looking profile is necessary but not sufficient to establish a
celestial origin. The fact that the \texttt{DASCH} candidates occur across
different plate series and pass the local morphology checks makes a
single generic artifact explanation less compelling, but does not
eliminate possible plate-specific systematics.

Source confusion or unresolved blending is also lower priority after
the astrometric and profile comparisons, but it can affect historical
photographic measurements in a field with broad and variable image
profiles. As \texttt{DASCH} plates have poorer angular resolution than the Palomar
red image, a single stellar-like \texttt{DASCH} detection could contain the unresolved
combined light of two or all three Palomar components rather than one source. 
A blended catalog measurement can shift in position and
brightness when the plate scale, seeing, or local background changes,
and different plate series may assign the measured flux to different
nearby sources. The different offsets of the three \texttt{DASCH} detections
therefore remain relevant when testing whether they represent one
object. \texttt{DASCH} photometric studies describe the importance of blending,
plate-dependent calibration, and source-extraction systematics in
crowded fields \citep{2013PASP..125..857T,2010AJ....140.1062L}. Our WCS refinement,
source-level matching, and empirical profile comparisons reduce this
concern, but cannot replace a direct multi-source fit at the native
plate resolution.

Finally, rapid optical variability can also occur in accretion-powered
systems. Reprocessing in an accretion disk or synchrotron emission from
a compact jet can produce strong optical flares on sub-hour timescales;
millisecond-to-minute optical variability has been observed in the
black-hole binary V404 Cygni \citep{Gandhi_2016}. Thermonuclear bursts
localized on accreting magnetic white dwarfs provide another example of
rapid optical activity \citep{Scaringi_2022}. Accretion-disk instabilities
can also produce dwarf-nova outbursts lasting days to weeks 
\citep{2001NewAR..45..449L}, consistent with the broad temporal bounds from the
neighboring \texttt{DASCH} exposures. These mechanisms are physically plausible 
for an individual candidate, but do not naturally account for
the Palomar triplet. Although no persistent binary counterpart has been
identified, a faint quiescent system cannot be excluded.

Taken together, large stellar flares and accretion-driven outbursts remain 
plausible explanations for individual \texttt{DASCH} candidates. A common-cause 
explanation for the Palomar triplet remains plausible, including a 
brief optical flash potentially multiply imaged by
gravitational lensing, or specular reflections from artificial material.
The current observations support an unusual excess of
transient-like, compact optical signals at the triple transient position 
in the \texttt{DASCH} historical archive, while leaving their physical origin open.

\section{Conclusions}

A robust image-processing and candidate-selection pipeline was rigorously applied
to 14,457 \texttt{DASCH} scanned photographic image cut-outs from 35 plate series over a hundred-year timescale 
for transient-like signals near the reported Triple Transients position and ten nearby
blank comparison fields. Source catalogs were obtained for 14,410 cut-outs with
4,505 receiving an accepted astrometric translation, and 850 passing the
ePSF-construction criteria. Across the 9,350 plate--field searches,
9,340 passed the coverage and noise checks. We retained initially 15 candidate
detections: five at the Triple Transients position and ten across the
comparison fields. The corresponding occurrence rates were 0.588\% and
0.118\%, respectively. The nominal one-sided probability of this
concentration under an equal-rate null hypothesis is $p=0.0086$.

Further visual inspection and vetting by highly experienced team members 
identified \texttt{ac21759}, \texttt{ac40196}, and \texttt{dnb01775} as the
strongest target-field candidates. Their measured blue magnitudes are
$B=11.95\pm0.04$, $14.37\pm0.07$, and $14.96\pm0.07$ at epochs
1919.66, 1947.31, and 1977.45, respectively. Their profiles are
compact with the cumulative-profile comparisons
particularly consistent for \texttt{ac21759} and \texttt{ac40196}, with \texttt{dnb01775} showing a
larger departure in the north--south direction. These morphological
comparisons support their interpretation as stellar source-like detections.

In summary, the approximately fivefold excess of selected signals at the
Triple Transients position compared to the 10 blank fields, their  stellar-like profiles, and the
previously reported short-lived POSS-I triplet provide
independent evidence that this Palomar triple transit region may host genuine transient optical
activity \citep{2024MNRAS.527.6312S} over decades. The \texttt{DASCH} detections are not positional
or temporal recoveries of the 1952 event, so the connection is
phenomenological rather than a proven identification of the same
source or mechanism. Large stellar flares of otherwise undetectable sources 
at the plate limits offer a plausible origin for individual \texttt{DASCH} candidates
\citep{Kowalski_2010,Davenport_2014,2016ApJ...828L..22S}, while a brief
optical flash, potentially multiply imaged by a gravitational lens, or
specular reflections of sunlight from artificial material remain possible
explanations for the Palomar multiplicity
\citep{2024MNRAS.527.6312S,Villarroel_2022,Villarroel_2025,Doherty_2026}.
These interpretations remain unconfirmed, and plate-copying and other
archival effects warrant further checks \citep{2024RASTI...3...73H}.
These results motivate deeper, independent
imaging and archival searches to test whether the observed excess is
astrophysical and to constrain its origin.

\begin{acknowledgments} 
This work has made use of data provided by Digital Access to a Sky Century@Harvard (\texttt{DASCH}), which has been partially supported by NSF grants AST-0407380, AST-0909073, and AST-1313370. Work on \dasch Data Release 7 received support from the Smithsonian American Women's History Initiative Pool. Z.T. thanks Q.A.P. for supervision and a research assistant position. Q.A.P. thanks the Hong Kong Research Grants Council for GRF research support under grants 17304024, 17326116, and 17300417. P.~S.~Pal is supported by a General Research Fund (GRF) grant from the Research Grants Council of the Hong Kong Special Administrative Region, China HKU-RMGS Funds (207300301,207301032; PI: Prof.~Q.~A.~Parker). We acknowledge use of archival photographic material and digitized survey products associated with the Palomar Observatory Sky Survey.
\end{acknowledgments}

\begin{contribution}
Q.~A.~P. contributed the research idea, manuscript preparation, and general supervision, direction, vetting, and oversight. Z.~T., P.~S.~P. and S.~S. contributed to data analysis, figures, and table preparation. S.~S. and A.~R. contributed to manuscript preparation, project timeline management, and quality control.
\end{contribution}

\facilities{\dasch \citep{dasch2012}, IRSA, Vizier \citep{10.26093/cds/vizier}} \software{Photutils \citep{photutils}, SExtractor(2.25.0) \footnote{\url{https://sextractor.readthedocs.io/en/latest/Introduction.html}} \citep{1996A&AS..117..393B}, Astropy \citep{2013A&A...558A..33A}, Astroquery \citep{2019AJ....157...98G}, NumPy \citep{Harris2020_numpy}, SciPy \citep{Virtanen2020_scipy}, Matplotlib \citep{Hunter2007_matplotlib}, pandas \citep{McKinney2010_pandas}, scikit-image \citep{scikit-image}}

\bibliography{reference}{}
\bibliographystyle{aasjournalv7.1}

\appendix

\section{Morphological Analysis of Blank-Field Detections}
\label{app:blank_morphology}

\renewcommand{\thefigure}{A\arabic{figure}}
\setcounter{figure}{0}
\renewcommand{\thetable}{A\arabic{table}}
\setcounter{table}{0}

We extended the profile analysis to the 3 blank-field detections
selected for visual follow-up: \texttt{ac32337} in Field~1 and
\texttt{ac32932} and \texttt{ac36701} in Field~8. For each detection, we
compared its profile with those of one-to-one positional matches between the
DASCH and FWHM-matched Palomar Blue source catalogs. We further restricted
the reference sample to sources whose background-subtracted \texttt{DASCH} peak
signals were within a factor of two of the detection, so that the comparison
sources had more similar signal levels and photographic profile quality.

\begin{figure*}[htp!]
\centering
\includegraphics[width=0.8\linewidth]{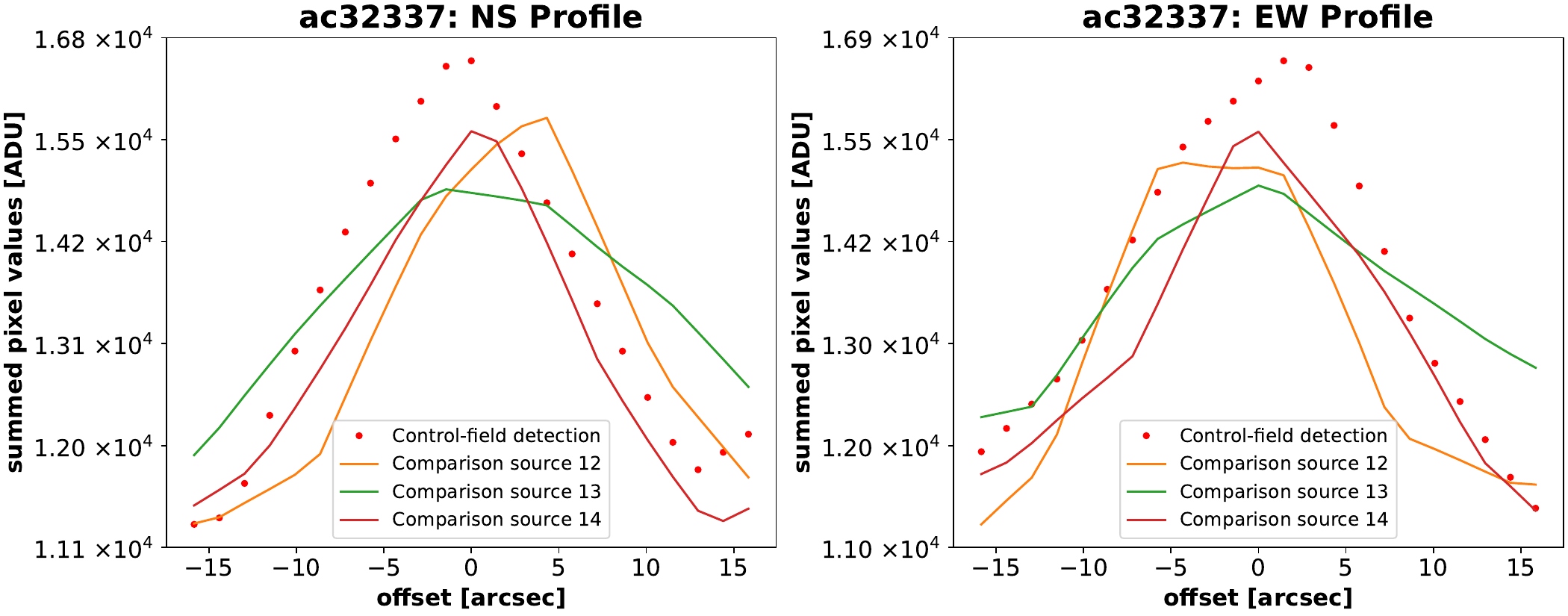}
\includegraphics[width=0.8\linewidth]{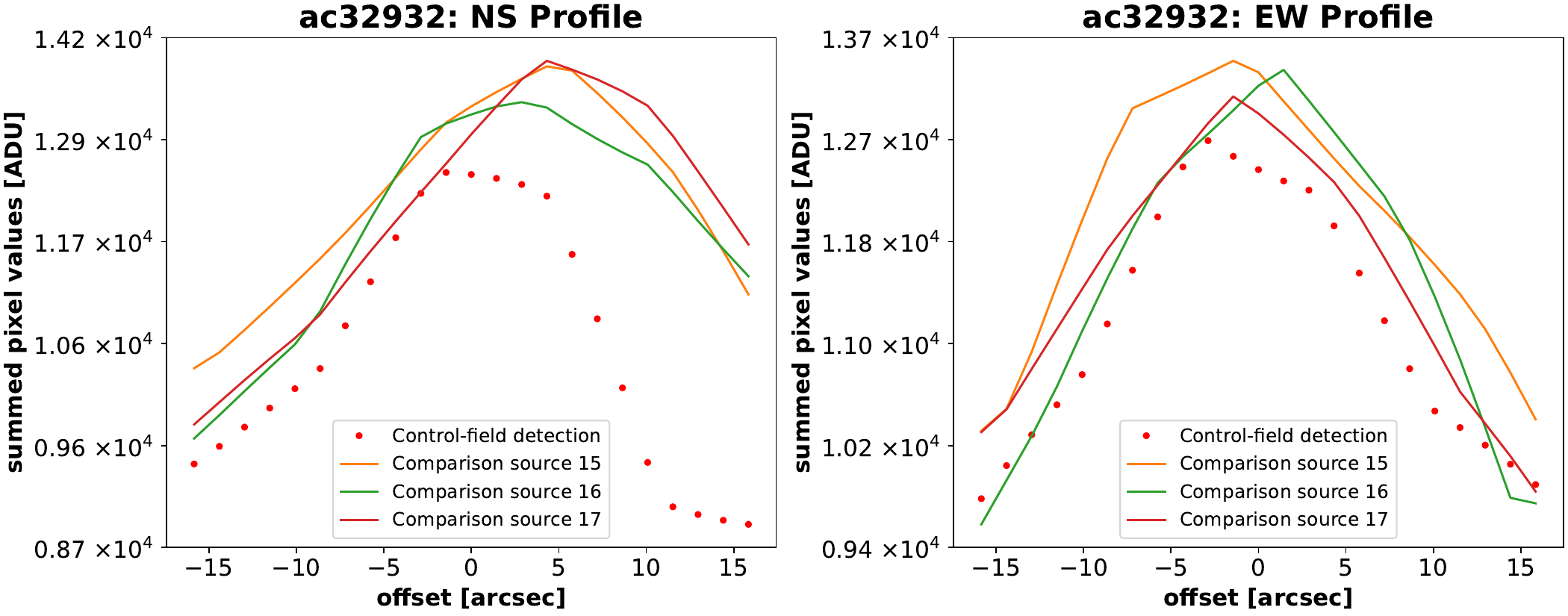}
\includegraphics[width=0.8\linewidth]{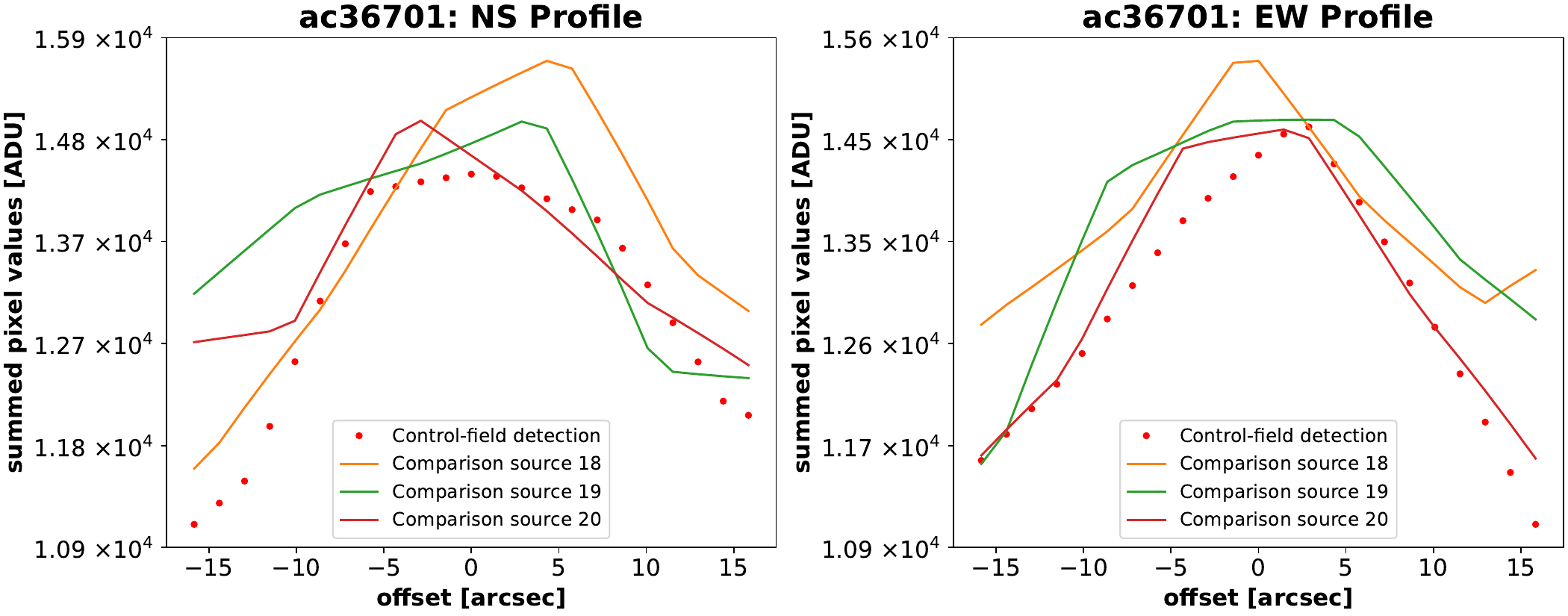}
\caption{North–south (left) and east–west (right) profiles of the Blank field candidates in the three best \texttt{DASCH} detections: ac32337 (top), ac32932 (middle), and ac36701 (bottom). Red points represent the transient candidate, while colored curves show selected comparison stars measured on the same plate. The x-axis gives the angular offset from the adopted source center, increasing toward the north or east; the y-axis is the linearly scaled sum of the original digitized scan values over a narrow strip perpendicular to the profile direction.}
\label{profiles_blank}
\end{figure*}

\begin{figure*}[htp!]
\centering
\includegraphics[width=0.8\linewidth]{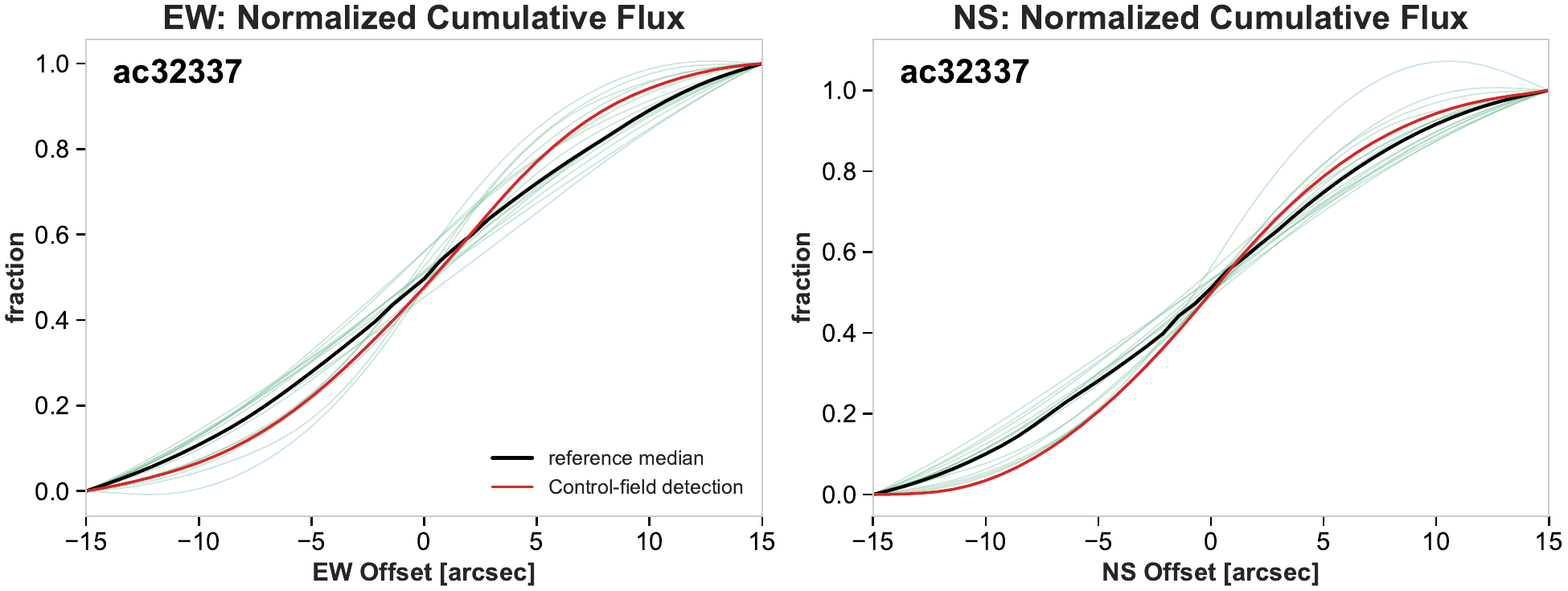}
\includegraphics[width=0.8\linewidth]{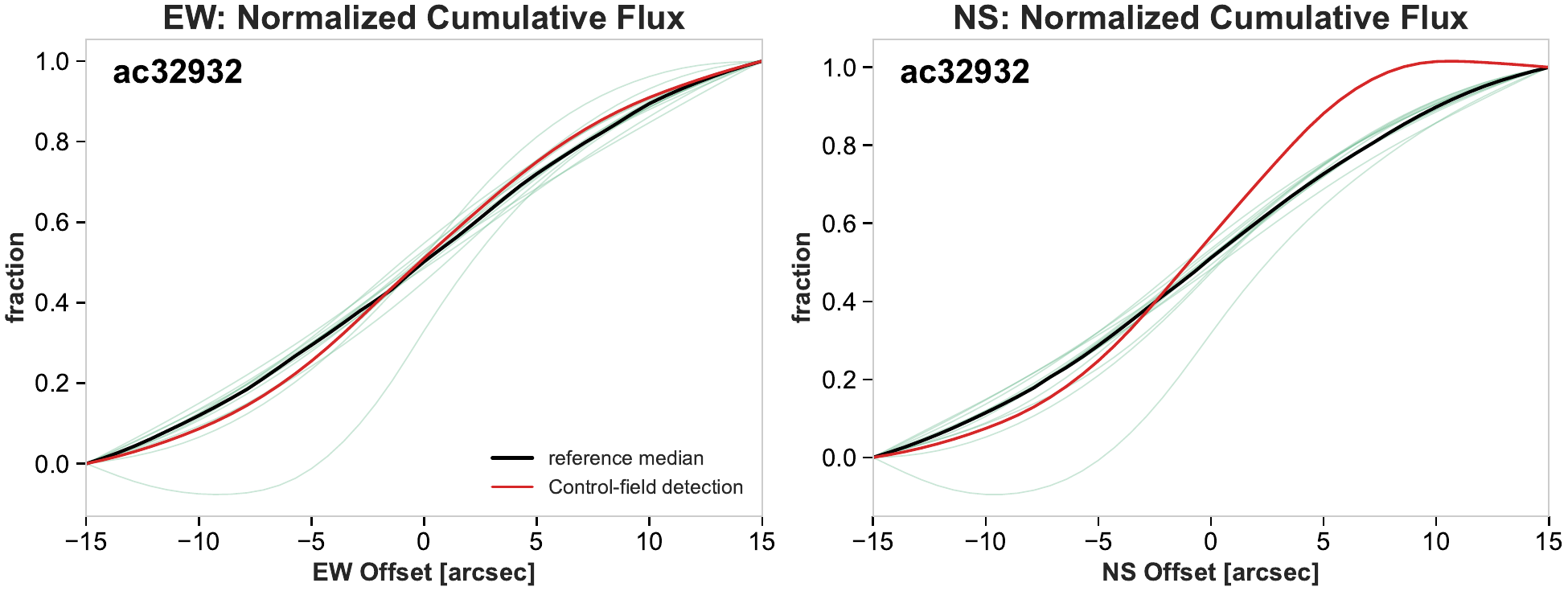}
\includegraphics[width=0.8\linewidth]{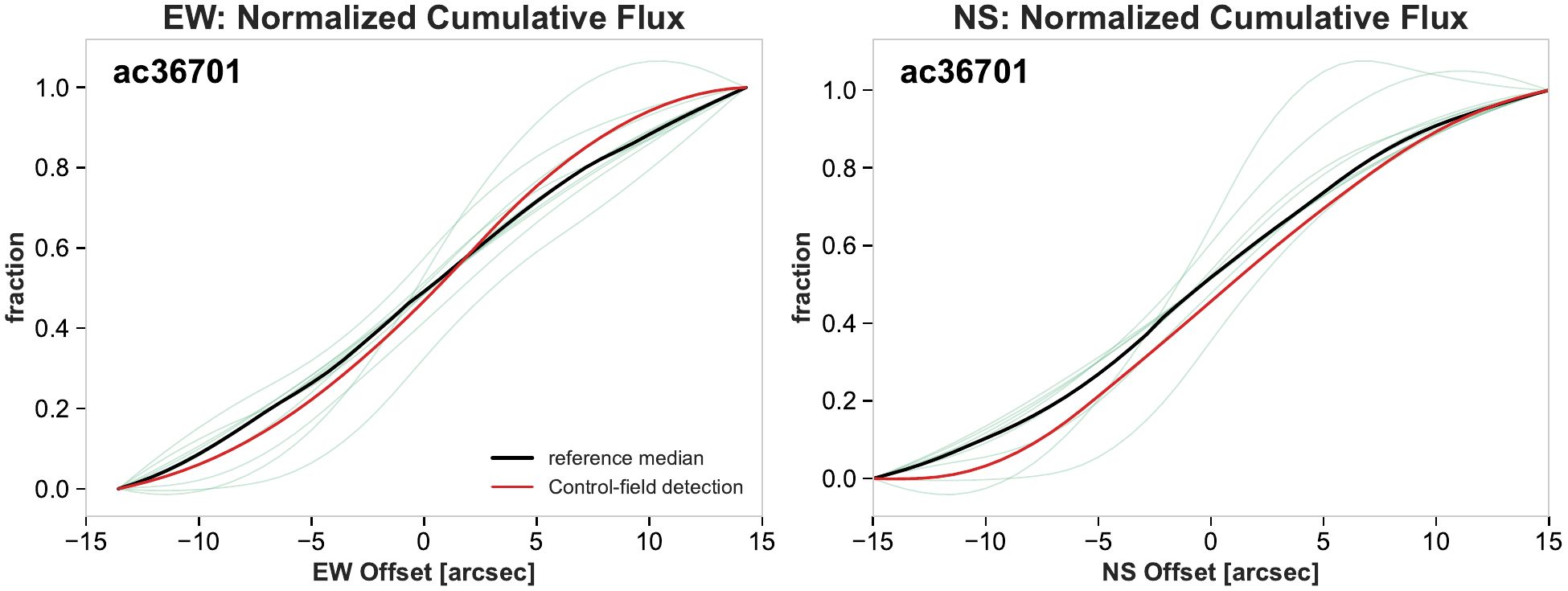}
\caption{Normalized cumulative-flux profiles of the blank field detections on plates ac32337 (top), ac32932 (middle), and ac36701 (bottom). The left and right columns show the east–west (E–W) and north–south (N–S) profiles, respectively. For each object, the background-subtracted, strip-summed signal was integrated over the fixed interval from \(-15''\) to \(+15''\) and divided by its terminal cumulative flux. The green curves represent brightness-matched, one-to-one matched reference stars on the corresponding plate; the black curve is their median profile, and the red curve is the transient candidate.}
\label{profile_blank_test}
\end{figure*}

Figure~\ref{profiles_blank} shows the direct strip-summed profiles,
which retain the original scan values and local background structure. For
the quantitative comparison, we used background-subtracted profiles,
integrated the signed signal over the fixed $-15''$ to $+15''$ interval, and
normalized the east--west (E--W) and north--south (N--S) cumulative profiles
independently by their respective final net signals. The resulting
normalized profiles are shown in Figure~\ref{profile_blank_test}.
For each direction, we measured the RMS deviation of the detection's
normalized cumulative profile from the median reference profile. Reference
RMS values were calculated against leave-one-out medians; the combined values
indicate residual samples from both directions. Table~\ref{tab:blank_profile_rms}
reports these distances and their empirical upper-tail ranks, $p_{\rm emp}$.

\input{Table_A1}

The E--W RMS of \texttt{ac32337} is nearly equal to the reference median,
while its N--S RMS is moderately larger; its combined RMS is only slightly
above the reference median. The E--W profile of \texttt{ac32932} is also
close to its reference median, but its N--S RMS is substantially larger,
making it the most discrepant of these three in the combined comparison.
For \texttt{ac36701}, the N--S RMS is larger than the reference median, but
its combined RMS remains close to the median reference value. Overall, the 
profiles of \texttt{ac32337} and \texttt{ac36701} are broadly compatible with 
the reference profiles, whereas \texttt{ac32932} shows a stronger north--south departure.

\section{Sensitivity Check to Candidate Search Thresholds}
\label{app:selection_sensitivity}

\renewcommand{\thetable}{B\arabic{table}}
\setcounter{table}{0}

To assess how strongly the candidate search depended on the adopted
thresholds, we repeated the search on the same 850 cut-outs
that passed the ePSF-construction stage. We varied the minimum peak, 
aperture S/N, stamp correlation, maximum ellipticity difference,
source-to-ePSF FWHM interval, search radius, and source-detection
threshold over the ranges listed in Table~\ref{tab:selection_sensitivity}.
Each parameter was varied separately while the others remained at
their baseline values. The background models, astrometric corrections,
and ePSFs were held fixed, and source extraction was repeated when
the detection threshold was changed. This test therefore examines
the sensitivity of the candidate search stage within the selected
cut-outs.

\input{Table_B1}

The baseline search yielded five detections at the Triple Transients
position and ten across the Palomar-blank fields. Across the tested
configurations, these counts ranged from three to six and from three
to seventeen, respectively. Changing the minimum stamp correlation
between 0.65 and 0.75 left both counts unchanged, whereas the aperture
S/N, FWHM interval, and search radius produced larger changes.
In particular, increasing the search radius from $20''$ to $30''$
increased the target count from three to six and the control count
from three to seventeen, illustrating the importance of applying
the same search area to both samples, while a larger radius would allow 
more source detections in.

Individual candidates showed different sensitivities to these cuts.
Of the three candidates selected for detailed morphological analysis in the triple transients field,
\texttt{ac21759} was retained in every configuration. The \texttt{ac40196}  detection
was excluded when the maximum ellipticity difference was reduced
to 0.20 or the FWHM interval narrowed to 0.75--1.25. The \texttt{dnb01775}
detection was excluded when the minimum peak S/N was raised to 4.5
or the aperture S/N requirement exceeded 35. Thus, the three preferred
candidates do not all remain selected under the strictest cuts,
despite their morphological agreement with comparison sources. 
We also examined the three visually selected control-field detections.
The source in \texttt{ac32337} in Field~1 was retained in all 15
configurations, while those in \texttt{ac32932} and \texttt{ac36701}
in Field~8 were retained in 14 and 13 configurations, respectively.
Both Field~8 sources fell outside the reduced $20''$ search radius,
with separations of $21.42''$ and $20.23''$ from the field center.
The \texttt{ac36701} detection was also excluded by the narrower
FWHM interval of 0.75--1.25, owing to its source-to-ePSF FWHM ratio
of 1.277. All three survived the tested changes to the signal,
correlation, ellipticity, and detection thresholds, showing that
stable candidate detections also occur in the comparison fields.

In summary, the candidate occurrence rate at the Triple Transients
position exceeded the Blank-Fields' detection in every configuration.
Among these 15 distinct configurations, the Triple Transients to Blank-Field 
rate ratio ranged from 2.94 to 9.99, with a median of 4.44 and a mean of
4.85. The persistence of this excess supports the conclusion that
it is not confined to the precise baseline thresholds.

\end{document}

%% file: Table_1.tex
\begin{deluxetable*}{ccccccccc}
\tablecaption{Intrinsic Properties of the Transient Plates from Different Telescopes. \label{tab_plate}}
\tablehead{\colhead{Plate-Id} & \colhead{Date} & \colhead{Telescope} & \colhead{Exposure}&  \colhead{Scale}  & \colhead{Resolution} & \colhead{Bkg} & \colhead{RMS} & \colhead{Transient} \\ 
\colhead{} & \colhead{(Year)} & \colhead{} & \colhead{(Min)} & \colhead{("/mm)} & \colhead{("/pixel)} & \colhead{counts} & \colhead{(counts)} & \colhead{det. ($\sigma$)} 
}
\startdata
ac21759 & 1919.6579 & 1.5'' Cooke Lenses & 59.0 & 606.4 & 1.44& 4073.68 & 51.24 & 8.1 \\  
ac40196 & 1947.3050 & 1.5'' Cooke Lenses & 70.0 & 606.4 & 1.44& 3373.09 & 122.62 & 4.5 \\  
dnb01775 & 1977.4473 & Damons North Blue & 36.18 & 577.3 & 1.44& 4390.7 & 252.15 & 4.2 \\\hline
\enddata
\end{deluxetable*}

%% file: Table_2.tex
\begin{deluxetable}{cccccccc}
\tablecaption{Triple Transients and Palomar-Blank Fields Search Summary
\label{tab:table_search_summary}}
\tabletypesize{\scriptsize}
\tablehead{
\colhead{Name} &
\colhead{R.A. (J2000)} &
\colhead{Decl. (J2000)} &
\colhead{$N_{\rm det}$} &
\colhead{$N_{\rm visual}$} &
\colhead{Median peak S/N} &
\colhead{Median FWHM (arcsec)} &
\colhead{Median ellipticity}
}
\startdata
Triple Transients & 21:18:10.4 & +50:22:43.4 & 5 & 3 & 4.80 & 17.80 & 0.182 \\
Field 1          & 21:18:24.2610 & +50:19:20.912 & 2 & 1 & 8.89 & 14.85 & 0.156 \\
Field 2          & 21:17:38.6600 & +50:23:54.242 & 2 & 0 & 5.62 & 15.84 & 0.250 \\
Field 3          & 21:18:10.1360 & +50:25:00.185 & 0 & 0 & \nodata & \nodata & \nodata \\
Field 4          & 21:18:05.6858 & +50:21:04.747 & 0 & 0 & \nodata & \nodata & \nodata \\
Field 5          & 21:18:30.4590 & +50:17:21.663 & 1 & 0 & 5.59 & 13.10 & 0.308 \\
Field 6          & 21:18:44.4484 & +50:24:44.452 & 1 & 0 & 4.92 & 18.53 & 0.448 \\
Field 7          & 21:17:34.1172 & +50:16:02.837 & 0 & 0 & \nodata & \nodata & \nodata \\
Field 8          & 21:18:04.8757 & +50:30:02.540 & 3 & 2 & 5.90 & 15.16 & 0.268 \\
Field 9          & 21:18:49.9652 & +50:22:33.318 & 1 & 0 & 4.98 & 15.33 & 0.450 \\
Field 10         & 21:17:47.6764 & +50:26:32.738 & 0 & 0 & \nodata & \nodata & \nodata \\
\enddata
\end{deluxetable}

%% file: Table_3.tex
\begin{deluxetable}{ccccccc}
\tablecaption{Comparison-stars Coordinates and PSF measurements
\label{tab:comparison-stars}}
\tablehead{
\colhead{Comparison} & \colhead{Gaia DR3} & \colhead{Ra} & \colhead{Dec} & \colhead{FWHM} & \colhead{Elon-} & \colhead{Ellip-} \\
\colhead{Star} & \colhead{ID} & \colhead{(J2000)} & \colhead{(J2000)} & \colhead{(")} & \colhead{-gation} & \colhead{-ticity}
}
\startdata
1 & 2171938367152383744 & 21:18:32.1860 & +50:21:38.175 & 13.55 & 1.43 & 0.301 \\
2 & 2171935004208030592 & 21:18:50.5539 & +50:18:00.144 & 9.90 & 1.34 & 0.255 \\
3 & 2171934621942270848 & 21:18:49.0034 & +50:15:24.719 & 6.77 & 1.17 & 0.149 \\
4 & 2171939299175294080 & 21:18:22.3154 & +50:22:21.154 & 26.67 & 1.87 & 0.465\\
5 & 2171933900386404352 & 21:18:59.3646 & +50:14:24.301 & 22.29 & 1.84 & 0.458 \\
6 & 2171935858891491840 & 21:18:19.0053 & +50:13:59.885 & 22.35 & 1.96 & 0.491 \\
7 & 2171935622683485184 & 21:19:01.8794 & +50:21:35.374 & 16.83 & 1.46 & 0.314 \\
8 & 2165944418174235648 & 21:17:33.6606 & +50:18:56.755 & 11.84 & 2.21 & 0.529 \\
9 & 2171951320775967872 & 21:18:18.5366 & +50:26:36.723 & 10.02  & 1.07 & 0.067 \\
10 & 2171936103710058368 & 21:18:10.7997 & +50:14:52.411 & 10.36 & 1.63 & 0.386 \\
11 & 2171937478109169920 & 21:18:16.4374 & +50:19:49.677 & 9.60 & 2.62 & 0.618 \\
\enddata
\end{deluxetable}

%% file: Table_4.tex
\begin{deluxetable*}{cccccccccc}
\tablecaption{Photometry Analysis of the Transient Plates. \label{tab_phot}}
\tabletypesize{\scriptsize}
\tablehead{\colhead{Plate-Id} & \colhead{Epoch} & \colhead{R.A.; Decl.} &  \colhead{Separation} & \colhead{AA} & \colhead{$\overline{FWHM}$} & \colhead{Elong-} & \colhead{Ellip-} & \colhead{Sextractor} & \colhead{Photutils}  \\
\colhead{} & \colhead{(Yr)} & \colhead{(J2000)} & \colhead{(")} & \colhead{(")} & \colhead{(")} & \colhead{ation} & \colhead{ticity} & \colhead{B-mag} & \colhead{B-mag}  
}
\startdata
ac21759 & 1919.6579 & 319.5416098; +50.3781246 & 4.50$\pm$1.13 & $10.53^{3.88}_{3.00}$ & $9.25\pm5.00$ & 1.056 & 0.053 & $11.95\pm0.04$ & $11.95\pm0.04$ \\ 
  &   &   &  [8.68, 4.26, 7.73] &   &   &   &   &   &   \\ 
ac40196 & 1947.3050 & 319.5424174; +50.3747987 & 14.28$\pm$1.26 & $12.06^{31.73}_{16.99}$ & $19.03\pm15.75$ & 1.552 & 0.356 & $14.32\pm0.08$ & $14.37\pm0.07$ \\ 
  &   &   &  [18.21, 14.52, 9.51] &   &   &   &   &   &   \\ 
dnb01775 & 1977.4473 & 319.5442992; +50.3779884 & 3.45$\pm$1.62 & $10.24^{16.06}_{10.90}$ & $24.51\pm15.90$ & 1.175 & 0.149 & $14.92\pm0.08$ & $14.96\pm0.07$ \\ 
  &   &   &  [6.11, 3.99, 3.36] &   &   &   &   &   &   \\ 
\enddata
\tablecomments{
Separation is calculated from RA = $319.543333~deg$, Dec = $50.3787222~deg$, with the error indicating the astrometric RMS residuals of the Gaia reference stars for the corresponding plate. The
three values on the following line give the distances to Palomar
components P1, P2, and P3, respectively, with coordinates RA = $319.544500~deg$, Dec = $50.3796806~deg$, RA = $319.543125~deg$, Dec = $50.3788056~deg$, and RA = $319.544542~deg$, Dec = $50.3770694~deg$. $AA = (Min\_Distance)^{HWHM_1}_{HWHM_2}$ in arcsec measures the minimum distance of the extracted sources, while $\overline{FWHM}$ in arcsec is the mean value with standard deviation of the FWHM of the extracted sources from the corresponding image cut-out. Both $AA$ and $\overline{FWHM}$ reflect the resolution of the original plate.}
\end{deluxetable*}

%% file: Table_5.tex
\begin{deluxetable}{cccccc}
\tablecaption{Normalized Cumulative-profile RMS Comparison \label{tab:profile_rms}}
\tablehead{
\colhead{Candidate} &
\colhead{Direction} &
\colhead{$N_{\rm ref}$} &
\colhead{Median reference RMS} &
\colhead{Candidate RMS} &
\colhead{$p_{\rm emp}$}
}
\startdata
ac21759  & E--W       & 6  & 0.1350 & 0.0223 & 1.000 \\
         & N--S       & 6  & 0.0616 & 0.0589 & 0.571 \\
         & E--W+N--S  & 6  & 0.1061 & 0.0443 & 1.000 \\
\hline
ac40196  & E--W       & 23 & 0.0299 & 0.0284 & 0.542 \\
         & N--S       & 23 & 0.0355 & 0.0063 & 1.000 \\
         & E--W+N--S  & 23 & 0.0428 & 0.0206 & 0.833 \\
\hline
dnb01775 & E--W       & 20 & 0.0365 & 0.0371 & 0.476 \\
         & N--S       & 20 & 0.0245 & 0.0715 & 0.095 \\
         & E--W+N--S  & 20 & 0.0338 & 0.0568 & 0.143 \\
\enddata
\tablecomments{
$N_{\rm ref}$ is the number of valid brightness-matched reference sources
used in the corresponding comparison. The empirical upper-tail rank $p_{\rm emp}$ is
defined as the fraction of leave-one-out reference scores that are at least
as discrepant as the candidate.
}
\end{deluxetable}

%% file: Table_6.tex
\begin{deluxetable*}{ccccccc}
\tablecaption{Neighboring Exposures with Limiting Magnitudes Fainter
than the Candidate Detections
\label{tab:adjacent_deeper_exposures}}
\tabletypesize{\scriptsize}
\tablewidth{0pt}
\tablehead{
\colhead{Reference detection} &
\colhead{$m_{\rm det}$} &
\colhead{Comparison exposure} &
\colhead{Time} &
\colhead{$t_{\rm exp}$} &
\colhead{$\Delta t$} &
\colhead{$m_{\rm lim}$} \\
\colhead{} &
\colhead{(mag)} &
\colhead{} &
\colhead{(year)} &
\colhead{(min)} &
\colhead{(days)} &
\colhead{(mag)}
}
\startdata
\texttt{ac21759} & 11.95 &
\texttt{ac21684} & 1919.6061 &
57 & $-18.94$ & 12.484 \\
& &
\texttt{ac21870} & 1919.7648 &
60 & $+39.00$ & 12.114 \\
\hline
\texttt{ac40196} & 14.37 &
\texttt{rh14178} & 1946.9451 &
60 & $-131.36$ & 14.572 \\
& &
\texttt{ac40263} & 1947.4747 &
118 & $+61.93$ & 14.902 \\
\hline
\texttt{dnb01775} & 14.96 &
\texttt{dnb01578} & 1976.8634 &
35 & $-213.27$ & 15.096 \\
& &
POSS-II blue & 1989.6556 &
60 & $+4459.03$ & 22.5 \\
\hline
POSS-I red & $\sim15$ &
\texttt{rh15774} & 1951.8028 &
86 & $-272.35$ & 15.804 \\
& &
\texttt{rh15903} & 1952.7706 &
57 & $+81.66$ & 15.232 \\
\enddata

\tablecomments{
DASCH exposures are the nearest available preceding and following
cut-outs with APASS-based limiting magnitudes fainter than
$m_{\rm det}$. No qualifying later DASCH exposure was found for
\texttt{dnb01775}; the POSS-II blue (Plate ID: 2638) non-detection is included with
an adopted limit of 22.5 mag.
Negative and positive $\Delta t$ indicate observations before and
after the reference detection.
DASCH detection magnitudes are in Johnson $B$; comparisons with
POSS-I red and POSS-II photographic blue involve different passbands.
}
\end{deluxetable*}

%% file: Table_7.tex
\begin{deluxetable*}{llccc}
\tablecaption{Astronomical Twilight at the Candidate and POSS-I Red Exposure Sites \label{tab:solar_twilight}}
\tablewidth{0pt}
\tablehead{
\colhead{Exposure} &
\colhead{Observatory $(\phi,\lambda_{\rm E})$} &
\colhead{Astronomical dusk (UTC)} &
\colhead{Astronomical dawn (UTC)} &
\colhead{Exposure interval (UTC)}
}
\startdata
\texttt{ac21759} &
Cambridge, MA $(+42.381^\circ,-71.128^\circ)$ &
1919-08-29 01:08 &
1919-08-29 08:24 &
1919-08-29 03:08--04:07 \\
\texttt{ac40196} &
Oak Ridge Observatory, MA $(+42.505^\circ,-71.558^\circ)$ &
1947-04-22 01:18 &
1947-04-22 08:11 &
1947-04-22 07:23--08:33 \\
\texttt{dnb01775} &
Oak Ridge Observatory, MA $(+42.505^\circ,-71.558^\circ)$ &
1977-06-13 02:38 &
1977-06-13 06:54 &
1977-06-13 06:14--06:50 \\
POSS-I red &
Palomar Observatory $(+33.356^\circ,-116.863^\circ)$ &
1952-07-19 04:35 &
1952-07-19 11:13 &
1952-07-19 08:52--09:42 \\
\enddata
\tablecomments{Astronomical dusk and dawn are the descending and rising crossings, respectively, of solar altitude $h_\odot=-18^\circ$.}
\end{deluxetable*}

%% file: Table_A1.tex
\begin{deluxetable}{lccccc}
\tablecaption{Normalized Cumulative-Profile RMS Comparison for Blank-Field Detections
\label{tab:blank_profile_rms}}
\tablehead{
\colhead{Detection} &
\colhead{Direction} &
\colhead{$N_{\rm ref}$} &
\colhead{Median reference RMS} &
\colhead{Detection RMS} &
\colhead{$p_{\rm emp}$}
}
\startdata
\texttt{ac32337} & E--W      & 15 & 0.0416 & 0.0417 & 0.500 \\
                 & N--S      & 15 & 0.0314 & 0.0451 & 0.313 \\
                 & E--W+N--S & 15 & 0.0381 & 0.0434 & 0.375 \\
\hline
\texttt{ac32932} & E--W      & 13 & 0.0245 & 0.0252 & 0.500 \\
                 & N--S      & 13 & 0.0218 & 0.0843 & 0.143 \\
                 & E--W+N--S & 13 & 0.0242 & 0.0622 & 0.214 \\
\hline
\texttt{ac36701} & E--W      & 10 & 0.0305 & 0.0364 & 0.545 \\
                 & N--S      & 10 & 0.0262 & 0.0477 & 0.364 \\
                 & E--W+N--S & 10 & 0.0394 & 0.0426 & 0.545 \\
\enddata
\tablecomments{
$N_{\rm ref}$ is the number of valid brightness-matched reference sources
used in the corresponding comparison. The empirical upper-tail rank $p_{\rm emp}$ is
defined as the fraction of leave-one-out reference scores that are at least
as discrepant as the candidate.
}
\end{deluxetable}

%% file: Table_B1.tex
\begin{deluxetable*}{lcccc}
\tabletypesize{\footnotesize}
\tablewidth{0pt}
\tablecaption{Sensitivity Check of the Candidate Search at Individual Thresholds \label{tab:selection_sensitivity}}
\tablehead{
\colhead{Parameter} &
\colhead{Value} &
\colhead{$N_{\rm target}$} &
\colhead{$N_{\rm control}$} &
\colhead{Rate ratio}
}
\startdata
Minimum peak S/N
    & 3.5 & 6 & 12 & 4.99 \\
    & 4.0 & 5 & 10 & 4.99 \\
    & 4.5 & 4 &  9 & 4.44 \\
\hline
Aperture S/N
    & $>25$ & 5 & 17 & 2.94 \\
    & $>30$ & 5 & 10 & 4.99 \\
    & $>35$ & 4 &  6 & 6.66 \\
\hline
Minimum stamp correlation
    & 0.65 & 5 & 10 & 4.99 \\
    & 0.70 & 5 & 10 & 4.99 \\
    & 0.75 & 5 & 10 & 4.99 \\
\hline
Maximum ellipticity difference
    & 0.20 & 4 &  7 & 5.71 \\
    & 0.26 & 5 & 10 & 4.99 \\
    & 0.30 & 5 & 12 & 4.16 \\
\hline
Source/ePSF FWHM
    & $0.65$--$1.35$ & 5 & 15 & 3.33 \\
    & $0.70$--$1.30$ & 5 & 10 & 4.99 \\
    & $0.75$--$1.25$ & 3 &  7 & 4.28 \\
\hline
Search radius
    & $20''$ & 3 &  3 & 9.99 \\
    & $25''$ & 5 & 10 & 4.99 \\
    & $30''$ & 6 & 17 & 3.53 \\
\hline
Detection threshold
    & $2.5\sigma$ & 5 & 12 & 4.16 \\
    & $3.0\sigma$ & 5 & 10 & 4.99 \\
    & $3.5\sigma$ & 4 & 11 & 3.63
\enddata
\tablecomments{
Each parameter was varied independently, with all other parameters fixed at their 
baseline values. The middle row of each group corresponds to the baseline. $N_{\rm target}$ 
and $N_{\rm control}$ denote the numbers of detected plates at the Triple Transients 
position and the overall ten blank fields. The total search numbers are 850 for transient 
field and 8,490 for 10 blank fields. The rate ratio is calculated by: 
$(N_{\rm target}/850)/(N_{\rm control}/8490)$.
}
\end{deluxetable*}